\documentclass[11pt,a4paper]{article}
\usepackage[T1]{fontenc}
\usepackage{lmodern}
\usepackage[margin=1in]{geometry}
\usepackage{amsmath,amssymb,amsthm,booktabs,microtype}

\usepackage{graphicx,caption,placeins,xurl}
\usepackage[hidelinks]{hyperref}
\hypersetup{pdftitle={Spatial and Temporal Variation in the Predictive Performance of Nonlinear Dengue Forecasting Models in the Philippines},
 pdfauthor={Clarenz B. Magsakay},pdfsubject={Retrospective evaluation of regional dengue forecasts}}
\renewcommand{\arraystretch}{1.12}
\makeatletter
\renewcommand{\@seccntformat}[1]{\csname the#1\endcsname.\enspace}
\makeatother
\newcommand{\RMSE}{\operatorname{RMSE}}
\newcommand{\WIS}{\operatorname{WIS}}
\title{Spatial and Temporal Variation in the\\Predictive Performance of Nonlinear Dengue\\Forecasting Models in the Philippines}
\author{Clarenz B. Magsakay\\[3pt]\small Department of Mathematics, Saint Louis University, Baguio City, Philippines}
\date{}
\begin{document}
\makeatletter
\renewcommand{\@maketitle}{%
  \newpage\null\vspace{0.75em}%
  \begin{center}
  {\LARGE \@title\par}
  \vspace{1.15em}
  {\large\lineskip .5em\begin{tabular}[t]{c}\@author\end{tabular}\par}
  \end{center}\par\vspace{.5em}}
\makeatother
\maketitle

\begin{abstract}
Dengue case counts for 2021--2025 were used to assess whether more accurate forecasts provided earlier warnings of sustained high counts in 18 Philippine regions. Negative binomial regression models, gradient-boosted trees and four neural network architectures were compared using 1,890 forecasts at each forecast interval in 2024--2025. Modeling the three most recent weekly changes in log case counts with cubic splines instead of linear terms reduced the root mean squared error (RMSE) of the Bayesian model from 123.86 to 111.31 cases one week in advance and from 216.79 to 204.56 cases four weeks in advance. Including the change between consecutive two-week totals reduced RMSE for the following month by 5.83\%. In 15 regions, adding air temperature, specific humidity and rainfall to a separate spline model reduced four-week RMSE by 7.45\% with annual seasonality alone and by 2.46\% with annual and semiannual seasonality. An episode began when two weeks at or below the regional 90th percentile for 2021--2023 were followed by two weeks above it. For predictions made four weeks in advance, 79.6\% of the net reduction in squared error from using splines occurred when the latest count exceeded this threshold. The Bayesian spline model anticipated 17 of 31 episodes and issued 23 false warnings. A gated recurrent unit (GRU) using four weekly counts had an RMSE of 197.04 cases, anticipated 20 episodes and issued 17 false warnings. Averaging the forecasts yielded an RMSE of 197.44 cases, 19 detections and 14 false warnings. Training the GRU to correct spline forecasts increased RMSE to 270.20 cases, detections to 28 and false warnings to 182. With a simulated one-week reporting delay, detections at least two weeks before onset decreased from 13 to eight for the GRU and from nine to eight for the spline model. Since both years informed model selection, independent validation is needed.
\end{abstract}


\section{Introduction}\label{sec:intro}

Reported dengue cases in the Cordillera Administrative Region increased from 7,020 in July 2024 to 9,659 in August \cite{DOHmB}. However, the number of cases reported in the last two morbidity weeks ending in August was approximately 25\% lower than that recorded in the preceding two weeks \cite{DOH2026}. The monthly totals did not reflect this decrease.

Philippine studies have examined associations of weather and mosquito indices with reported dengue cases \cite{Carvajal2018,Cruz2024}, the spatial distribution of cases and national forecasts \cite{Olana2025,Olana2026}. In Quezon City, Senson et al.~\cite{Senson2026} evaluated machine learning models using epidemiological, meteorological, environmental and socioeconomic variables. Eligado et al.~\cite{Eligado2026} applied a long short-term memory network to the residuals of seasonal autoregressive moving average models fitted to components of the weekly series.

An error of 100 cases contributes as much to the sum of squared errors as 100 errors of 10 cases each. More accurate forecasts when counts are already high may therefore have little bearing on the time available to respond to the initial increase.

Generalized additive models and neural networks have been compared for dengue forecasting in S\~ao Paulo \cite{Baquero2018}. In Rio de Janeiro, Chen and Moraga \cite{ChenMoraga2025} compared statistical and machine learning models with and without climatic variables and evaluated combinations of their forecasts. In 27 Brazilian capital cities, a gated recurrent unit was used to predict weekly dengue morbidity rates at several forecast intervals jointly, while separate gradient-boosted models were fitted for each interval \cite{Silva2026}. For a given number of previous weeks, the present study used the same outcome and forecast dates to compare how each model represented the sequence of case counts.

Averaging two forecasts and estimating a correction to one of them require different information. The arithmetic mean can be calculated as soon as the two forecasts are available \cite{Wang2023}. An adjustment estimated from previous forecast errors depends on how closely the earlier errors resemble those encountered subsequently. In the dengue forecasting challenge described by Johansson et al.~\cite{Johansson2019}, probabilities assigned to seasonal outcomes were averaged across models. For weekly regional counts, the corresponding comparison concerns the predicted count in a single week and the warning issued when the predicted count exceeds a regional threshold.

The first objective was to compare the accuracy of weekly forecasts across regions, years and models. The second was to determine whether weekly case counts improved monthly forecasts and whether weather variables improved forecasts after accounting for seasonality. The third was to compare averaging forecasts with estimating a correction to the Bayesian spline forecast. The fourth was to determine whether lower forecast errors were accompanied by earlier warnings of sustained high counts and fewer false warnings. The effect of a delay in reporting was also evaluated.

\section{Data and forecasting procedures}\label{sec:data}

\subsection{Weekly regional dengue case counts}

Weekly dengue case counts for 2021--2025 were obtained from the Philippine Department of Health (DOH) \cite{DOH2026}. The 28,915 provincial and city records with positive counts were aggregated by year, morbidity week and region. All 18 regional classifications were retained, including the Negros Island Region and the Bangsamoro Autonomous Region in Muslim Mindanao (BARMM). The outcome was the number of reported dengue cases assigned to each region and morbidity week. The dates on which the reports were received were unavailable.

\begin{figure}[!htb]
\centering
\includegraphics[width=142mm]{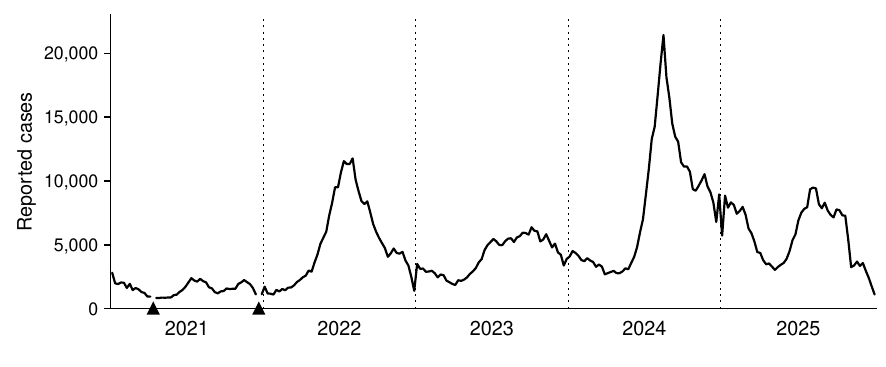}
\caption{Weekly reported dengue cases across 18 regions. Triangles indicate incomplete data.}
\label{fig:counts}
\end{figure}

Data were available for 4,696 of 4,698 combinations of region and week. The counts for Bicol in week 15 and Caraga in week 51 of 2021 were missing. Since the absence of a record could indicate zero cases or incomplete reporting, training observations requiring either value were excluded. The recorded totals may also exclude reports from individual localities. Across the 18 regions, reported cases reached 21,430 in week 33 of 2024 and 9,478 in week 32 of 2025 (Figure~\ref{fig:counts}).

\subsection{Forecast periods and data availability}

Let \(Y_{rt}\) denote the number of reported dengue cases in region \(r\) during week \(t\). For forecasts made \(k=1\) or \(k=4\) weeks in advance, the most recent count was assumed to be \(Y_{r,t-k}\). The forecast refers to the target week alone. For instance, a forecast made in week 29 for week 33 estimates the number of cases in week 33. Under the persistence model, the forecast is equal to the latest observed count, \(\widehat Y^{\,P}_{rt,k}=Y_{r,t-k}\).

Reporting delays and subsequent revisions may affect the counts available at the time a forecast is made \cite{Beesley2022,Koemen2026}. Since dated versions of the weekly records were unavailable, the analysis used the archived counts. Reports based on incompatible calendars and cumulative counts were excluded from model estimation. The 2026 bulletins are discussed separately in Section~\ref{sec:bulletins}.

\newpage

Twelve consecutive weekly counts through week \(t-k\) were required for the weekly comparison to permit comparisons using the same forecast dates. The weekly regression models used the most recent four counts. The machine learning models used either four or 12 counts. The models were fitted annually and the predictors were updated weekly. For forecasts made one and four weeks in advance in 2024, the initial estimation samples consisted of 2,566 and 2,459 observations through weeks 52 and 49 of 2023, respectively. For 2025, the corresponding samples consisted of 3,502 and 3,395 observations through the same weeks of 2024. The shorter estimation periods required to model forecast errors are described in Section~\ref{sec:learn}.

Each region contributed 52 forecasts in 2024 and 53 in 2025, or 1,890 forecasts across all regions at each forecast interval. Observations from both years had been examined in selecting the spline terms (Appendix~\ref{app:search}). The same period was subsequently used to compare machine learning models and forecast combinations. Although model parameters were estimated from earlier observations, the comparisons remain exploratory \cite{Cawley2010}.

\section{Model specification and evaluation}\label{sec:methods}
\subsection{Weekly case counts and their successive changes}

The four most recent weekly counts were expressed in terms of the latest count and the three successive changes in their logarithms. Let \(\ell_j=\log Y_{r,t-k-j}\) for \(j=0,\ldots,3\), and let \(L=\ell_0\). Each weekly change was calculated as
\begin{equation}
  g_j=\ell_j-\ell_{j+1}
     =\log\left(\frac{Y_{r,t-k-j}}{Y_{r,t-k-j-1}}\right),
     \qquad j=0,1,2 .
  \label{eq:changes}
\end{equation}
All observed regional counts were positive. Since \(\ell_j=L-\sum_{h=0}^{j-1}g_h\) for \(j\geq1\), the four log counts can be recovered from \(L,g_0,g_1,g_2\). A linear combination of these variables can therefore be expressed as a linear combination of the four log counts. Both model specifications use the same observations.

A negative binomial distribution with conditional mean \(\mu_{rt}\) and variance \(\mu_{rt}+\mu_{rt}^2/\phi\) was assumed for \(Y_{rt}\), where \(\phi>0\). Seasonality was represented by \(z_t=(1,\sin(2\pi w_t/52),\allowbreak\cos(2\pi w_t/52))^\top\), where \(w_t\) denotes the morbidity week. Weeks 53 and 1 have the same seasonal component. For each year and forecast interval, the model was specified as
\begin{equation}
  \log\mu_{rt}=L+z_t^\top(\alpha+b_r)
         +\beta_L\widetilde L+\sum_{j=0}^{2} f_j(\widetilde g_j).
  \label{eq:predictor}
\end{equation}
\newpage
A tilde indicates a variable standardized using the training data. The offset \(L\) expresses the expected count relative to the latest count, while \(\beta_L\) allows the overall coefficient of \(L\) to differ from one. The vector \(b_r\) represents regional deviations from the common intercept and seasonal coefficients. The functions \(f_j\) were assumed to be the same across regions.

The linear model assumes \(f_j(x)=\beta_jx\). In the nonlinear model, each \(f_j\) was represented by a natural cubic regression spline with five knots determined from the training data. Each centered spline has one linear and three penalized components. The slope can therefore vary with the magnitude and direction of each weekly change. Weather variables and interactions among changes were excluded from this comparison.

\subsection{Estimation of model parameters and predictive distributions}

Both regression specifications were fitted separately using restricted maximum likelihood (REML) in \texttt{mgcv} \cite{Pedersen2019,Wood2011} and hierarchical Bayesian estimation. The spline spaces across methods were matched by transforming the penalized basis while preserving its linear component \cite{Wood2016}. The Bayesian model used prior distributions for the coefficients and their scales, while the spline penalties in \texttt{mgcv} were estimated using REML (Appendix~\ref{app:fit}).

For the Bayesian models, the conditional means and negative binomial distribution functions were averaged over the posterior draws. For the models fitted using REML, the distribution of the log mean was approximated by a normal distribution with mean \(\hat\eta\) and variance \(s^2\), resulting in a predictive mean of \(\exp(\hat\eta+s^2/2)\). The negative binomial distribution function was integrated over this distribution using 32-point Gauss--Hermite quadrature with the dispersion parameter held at its estimated value. For both methods, the quantile at probability \(p\) was the smallest integer at which the predictive distribution function reached or exceeded \(p\).

\subsection{Measures of predictive performance}\label{sec:metrics}

For each forecast interval, the root mean squared error \(\RMSE=(n^{-1}\sum_i e_i^2)^{1/2}\), mean absolute error (MAE) and mean error (bias) were calculated using \(e_i=\widehat\mu_i-y_i\). Each of the \(n=1{,}890\) observations in the 18-region comparison was weighted equally. The RMSE was also calculated separately for each region and year.

Let \(q_{ip}\) denote the predicted quantile at probability \(p\in\mathcal{P}=\{0.05,0.25,0.50,0.75,0.95\}\). The mean weighted interval score (WIS) \cite{Bracher2021} was calculated as
\begin{equation}
 \WIS=\frac{2}{n|\mathcal{P}|}\sum_{i=1}^{n}\sum_{p\in\mathcal{P}}
   \bigl(p-\mathbf{1}\{y_i<q_{ip}\}\bigr)(y_i-q_{ip}).
 \label{eq:wis}
\end{equation}
A lower WIS indicates better predictive performance. Coverage was the percentage of observations within the interval, including its endpoints. Width was the difference between the interval limits. Predictive intervals were evaluated only for the negative binomial regression models.

Paired differences in RMSE were evaluated using a circular block bootstrap \cite{Politis1991}. Blocks of consecutive weeks were sampled jointly for all regions and models, with starting weeks selected uniformly with replacement. Sampling continued from the first week whenever a block extended beyond the last week. Each sample was truncated at 105 weeks. For the original regression comparisons, 100,000 samples were drawn for each block length of four, eight and 13 weeks after an initial calculation using 10,000 samples for four and eight weeks. The comparisons of standalone and combined forecasts used 20,000 paired samples for each block length of eight and 13 weeks. The central 95\% ranges describe variation conditional on the forecasts. The models were neither refitted nor reselected in the resamples.

\clearpage
\subsection{Machine learning models and combinations of weekly forecasts}\label{sec:learn}

Five model families were fitted to the regional series. Extreme gradient boosting (XGBoost) \cite{Chen2016} and a multilayer perceptron (MLP) used the observations at successive lags as separate predictors. A gated recurrent unit (GRU) \cite{Cho2014} and a long short-term memory (LSTM) network \cite{Hochreiter1997} summarized the observations in chronological order using a recurrent state. A temporal convolutional network (TCN) \cite{Bai2018} applied filters at successively wider intervals within the observed sequence. The comparison of four and 12 weeks of case counts within each family resulted in ten specifications.

Let \(x\) denote the logarithms of the available counts, their consecutive differences, the regional indicators and the sine and cosine terms for the target week. A separate model was fitted for each forecast interval using all regions. Let \(P\) be the most recent count, \(B\) the Bayesian spline forecast and \(Y\) the reported count in the target week. Since both \(P\) and \(B\) were positive, the standalone forecast \(D\), the equal average \(A\) and the corrected forecast \(C\) were defined by
\begin{equation}
 D=P\exp\{f(x)\}, \qquad A=\frac{B+D}{2}, \qquad C=B\exp\{g(x)\}.
 \label{eq:ml}
\end{equation}
The functions \(f\) and \(g\) were estimated separately. For neural networks, \(D\) and \(C\) were calculated for each initialization and then averaged separately on the count scale. A value of zero for \(f\) gives the persistence forecast, while a value of zero for \(g\) retains the spline forecast. The weights in \(A\) were fixed before the combinations were evaluated. Although \(B\) was estimated using a Bayesian model, no posterior distribution was assigned to the parameters of \(g\).

For either estimated function, let \(\eta\) be the logarithm of its predicted mean, including the offset \(\log P\) or \(\log B\). A negative binomial loss was used for count prediction \cite{Salinas2020}. With size fixed at six, the loss per observation, apart from terms independent of \(\eta\), was
\begin{equation}
 \mathcal L(Y,\eta)=6\log(1+\exp z)+Y\log(1+\exp(-z)),\qquad z=\eta-\log 6.
 \label{eq:nbtraining}
\end{equation}
The derivative with respect to \(\eta\) is \(6(\exp\eta-Y)/(6+\exp\eta)\). Thus, at \(g(x)=0\) the direction of the adjustment depends on the error in the spline forecast. The common size parameter was used only for training the point forecasts.

For each observation used to estimate \(g\), the spline forecast was calculated from a model fitted before the target week. Forecasts for 2022 were obtained using 2021 observations. The spline model was subsequently refitted each year. For forecasts made four weeks in advance, the estimation samples for the correction consisted of 1,806 observations through week 49 of 2023 and 2,742 through week 49 of 2024. The standalone models were also refitted using these same observations and tuning options.

Training duration and tree depth were selected using two successive 26-week validation periods preceding each annual evaluation \cite{Tashman2000}. The principal comparison specified before fitting the machine learning models concerned forecasts made four weeks in advance by the TCN using 12 weeks of counts and by the Bayesian spline model. The GRU using four weeks of counts was examined in greater detail after the standalone models had been compared. All ten specifications were retained for the comparison of forecast combinations. Appendix~\ref{app:learning} gives the estimation procedures. The warning criteria in Section~\ref{sec:warning} were applied after estimation.

\section{Predictive performance of the weekly models}\label{sec:results}

\subsection{Overall forecast accuracy}

The Bayesian spline model reduced RMSE by 10.1\% relative to the Bayesian linear model and by 3.4\% relative to persistence for forecasts made one week in advance (Table~\ref{tab:pooled}). For forecasts made four weeks in advance, the corresponding reductions were 5.6\% and 14.1\%. Both linear models had higher RMSEs than persistence at one week and lower RMSEs at four weeks.

\begin{table}[!htb]
\centering\small
\caption{Predictive performance for 1,890 weekly forecasts at each forecast interval, 2024--2025.}
\label{tab:pooled}
\setlength{\tabcolsep}{5.6pt}
\begin{tabular}{@{}clrrrrrrr@{}}
\toprule
\(k\) & Model & RMSE & MAE & Bias & WIS & \(C_{50}\) & \(C_{90}\) & \(W_{90}\)\\
\midrule
% Generated by python/make_tables.py
1 & Persistence & $115.17$ & $58.74$ & $1.48$ & --- & --- & --- & --- \\
 & Bayesian linear & $123.86$ & $64.57$ & $-10.30$ & $42.62$ & $59.6$ & $91.8$ & $287.4$ \\
 & Bayesian spline & $111.31$ & $57.40$ & $-0.57$ & $37.81$ & $60.1$ & $92.0$ & $270.7$ \\
 & REML linear & $123.87$ & $64.56$ & $-10.47$ & $42.62$ & $59.5$ & $91.8$ & $286.9$ \\
 & REML spline & $111.22$ & $57.36$ & $-0.44$ & $37.77$ & $59.9$ & $92.1$ & $270.4$ \\
\midrule
4 & Persistence & $238.24$ & $129.54$ & $4.06$ & --- & --- & --- & --- \\
 & Bayesian linear & $216.79$ & $120.23$ & $-24.74$ & $77.52$ & $49.1$ & $88.4$ & $431.5$ \\
 & Bayesian spline & $204.56$ & $113.33$ & $-16.63$ & $72.70$ & $50.0$ & $88.6$ & $424.6$ \\
 & REML linear & $216.96$ & $120.25$ & $-25.21$ & $77.57$ & $49.2$ & $88.4$ & $430.8$ \\
 & REML spline & $204.61$ & $113.27$ & $-17.03$ & $72.71$ & $49.9$ & $88.6$ & $423.9$ \\
\bottomrule
\end{tabular}
\par\smallskip
\begin{minipage}{.80\linewidth}\footnotesize
\(k\) denotes the number of weeks in advance. \(C_{50}\) and \(C_{90}\) denote the coverage percentages of the central 50\% and 90\% predictive intervals, respectively. \(W_{90}\) denotes the mean width of the 90\% interval in cases. Positive bias indicates overestimation.
\end{minipage}
\end{table}

The two spline models differed in RMSE by less than 0.10 case at both forecast intervals. Both had lower MAE and WIS than their linear counterparts. At one week, the use of splines decreased the mean width of the Bayesian 90\% predictive interval by 16.7 cases. The 90\% and 50\% intervals contained 92.0\% and 60.1\% of the observed counts, respectively. At four weeks, coverage was 88.6\% and 50.0\%, respectively.

\subsection{Sensitivity of the results to the selection of weeks}

At four weeks, the upper limit of the 95\% range for the difference in RMSE between the Bayesian spline and linear models was close to zero for eight-week blocks (Table~\ref{tab:blocks}). With 2,000,000 samples, the range was \([-23.145,0.022]\) cases. The upper limit varied from \(-0.045\) to \(0.101\) case across 20 sets of 100,000 samples. For 13-week blocks, both ranges included zero.

\begin{table}[!htb]
\centering\small
\caption{Differences in RMSE and central 95\% bootstrap ranges by block length, in cases.}
\label{tab:blocks}
\setlength{\tabcolsep}{4.6pt}
\begin{tabular}{@{}clrrrr@{}}
\toprule
\(k\)& Reference & Difference & 4 weeks & 8 weeks & 13 weeks\\
\midrule
% Generated by python/make_tables.py
1 & Bayesian linear & $-12.55$ & $[-22.43,\,-2.41]$ & $[-23.48,\,-0.91]$ & $[-23.66,\,0.39]$ \\
 & Persistence & $-3.86$ & $[-12.08,\,5.39]$ & $[-11.27,\,5.38]$ & $[-10.07,\,4.39]$ \\
 & REML spline & $0.09$ & $[-0.04,\,0.22]$ & $[-0.02,\,0.20]$ & $[-0.01,\,0.18]$ \\
\midrule
4 & Bayesian linear & $-12.23$ & $[-23.04,\,-0.57]$ & $[-22.99,\,-0.05]$ & $[-22.35,\,0.59]$ \\
 & Persistence & $-33.68$ & $[-61.00,\,-5.88]$ & $[-60.55,\,-4.30]$ & $[-55.65,\,-5.96]$ \\
 & REML spline & $-0.05$ & $[-0.18,\,0.09]$ & $[-0.19,\,0.10]$ & $[-0.19,\,0.11]$ \\
\bottomrule
\end{tabular}
\par\smallskip
\begin{minipage}{.83\linewidth}\footnotesize
The RMSE of the reference model was subtracted from that of the Bayesian spline model. Each range was based on 100,000 paired samples. Relative to persistence, the ranges included zero at one week and were below zero at four weeks. All ranges comparing spline models included zero.
\end{minipage}
\end{table}

Omitting each of the 102 four-week periods in turn yielded differences of \(-15.01\) to \(-7.57\) cases at one week and \(-14.32\) to \(-6.10\) cases at four weeks. Excluding week 53 of 2025 yielded \(-13.03\) and \(-12.63\) cases, while weighting the annual mean squared errors equally yielded \(-12.63\) and \(-12.29\) cases. After weeks 27--39 of 2024 were excluded without refitting, splines reduced RMSE for the remaining 1,656 forecasts from 96.69 to 91.59 cases at one week and from 166.13 to 160.46 cases at four weeks.

\clearpage
\subsection{Variation in forecast accuracy across years}\label{sec:years}

\begin{figure}[!htb]
\centering
\includegraphics[width=150mm]{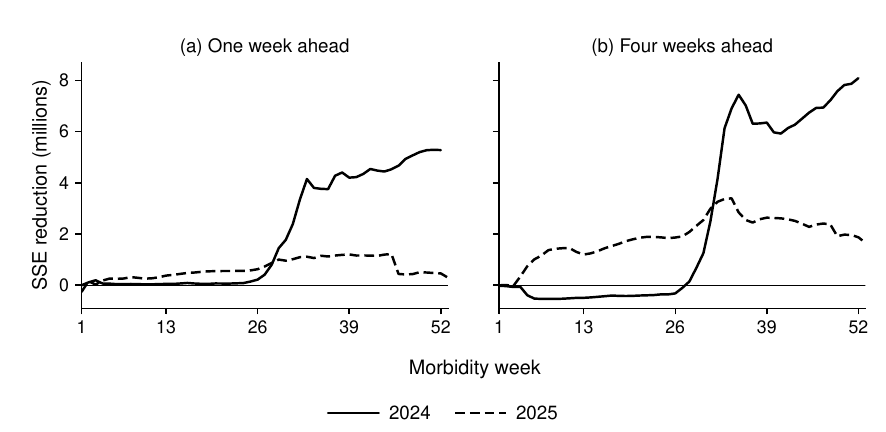}
\caption{Cumulative reduction in the sum of squared errors relative to the Bayesian linear model.}
\label{fig:time}
\end{figure}

To determine when the use of splines reduced forecast errors, the squared error of the Bayesian spline model was subtracted from that of the Bayesian linear model for each region \(r\) and week \(w\). Let \(D_{rw}\) denote this difference. Figure~\ref{fig:time} presents the cumulative reduction in the sum of squared errors (SSE) across all regions within each year. An increase in the cumulative difference indicates a lower SSE for the spline model during that week. Each year's percentage contribution was obtained by dividing its sum of \(D_{rw}\) by the corresponding sum for both years and multiplying by 100.

\begin{table}[!htb]
\centering\small
\caption{Annual RMSE by model and additional performance measures for the Bayesian spline model.}
\label{tab:annual}
\setlength{\tabcolsep}{6.3pt}
\begin{tabular}{@{}ccrrrrrr@{}}
\toprule
& & \multicolumn{3}{c}{RMSE (cases)} & \multicolumn{3}{c}{Spline model} \\
\cmidrule(lr){3-5}\cmidrule(l){6-8}
\(k\)& Year & Persistence & Linear & Spline & Bias & WIS & \(C_{90}\) (\%)\\
\midrule
% Generated by python/make_tables.py
1 & 2024 & $132.63$ & $148.28$ & $127.85$ & $-13.18$ & $45.08$ & $92.0$ \\
 & 2025 & $94.97$ & $93.91$ & $92.24$ & $11.80$ & $30.67$ & $91.9$ \\
\midrule
4 & 2024 & $267.89$ & $257.54$ & $240.18$ & $-55.42$ & $89.99$ & $85.8$ \\
 & 2025 & $205.03$ & $167.43$ & $162.17$ & $21.42$ & $55.73$ & $91.3$ \\
\bottomrule
\end{tabular}
\end{table}

For forecasts made one week in advance, the reduction in RMSE relative to the Bayesian linear model decreased from 20.43 cases in 2024 to 1.67 cases in 2025. The observations for 2024 accounted for 94.7\% and 83.0\% of the total reduction in SSE for the one- and four-week-ahead forecasts, respectively. Weeks 27--39 of 2024 accounted for 71.4\% and 68.5\% of these reductions. During this period, the use of splines reduced RMSE from 240.28 to 201.76 cases at one week and from 429.29 to 394.67 cases at four weeks. In contrast, RMSE increased by 16.62 and 10.47 cases, respectively, during weeks 40--53 of 2025.

The magnitude of the reduction in RMSE also varied with the reference model (Table~\ref{tab:annual}). For forecasts made four weeks in advance, the reduction relative to the linear model decreased from 17.36 cases in 2024 to 5.26 cases in 2025, while the reduction relative to persistence increased from 27.70 to 42.86 cases. The Bayesian spline model underestimated the weekly counts by an average of 55.42 cases in 2024 and overestimated them by 21.42 cases in 2025. Coverage of the 90\% predictive interval increased from 85.8\% to 91.3\%.

\clearpage
\subsection{Regional variation in forecast accuracy}\label{sec:regions}

For each region and year, the percentage reduction in RMSE was calculated as \(100(1-\RMSE_{\rm spline}/\RMSE_{\rm reference})\). Positive values indicate a lower RMSE for the spline model. When the observations for both years were combined, the Bayesian spline model had a lower RMSE than the Bayesian linear model in 17 of the 18 regions for one-week-ahead forecasts and in 16 regions for four-week-ahead forecasts. The median regional reductions were 11.5\% (interquartile range, 7.3--15.7\%) and 6.2\% (5.0--7.5\%), respectively. The reductions were observed in both years in 13 and 12 regions, respectively, with 10 regions recording reductions in all four comparisons.

\begin{figure}[!htb]
\centering
\includegraphics[width=150mm]{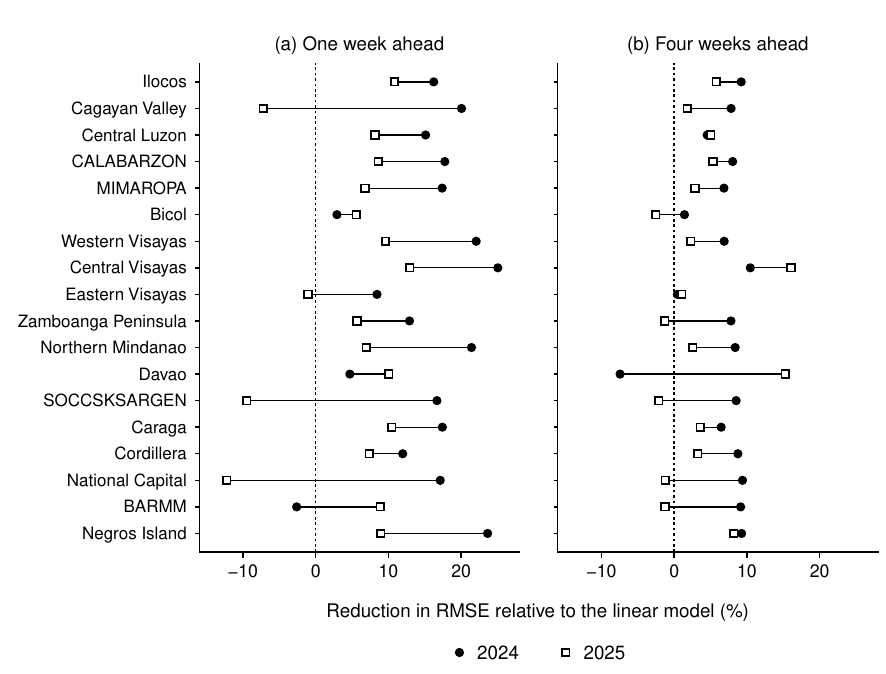}
\caption{Regional reductions in RMSE relative to the Bayesian linear model, 2024 and 2025.}
\label{fig:regional}
\end{figure}

The magnitude of the reduction in RMSE varied across regions and years (Figure~\ref{fig:regional}). The Spearman rank correlations between the regional percentage reductions in 2024 and 2025 were 0.24 and 0.15 for forecasts made one and four weeks in advance, respectively. In the National Capital Region, the use of splines reduced one-week-ahead RMSE by 17.1\% in 2024 but increased it by 12.2\% in 2025. Central Luzon, CALABARZON and Central Visayas accounted for 52.7\% and 55.2\% of the total reductions in SSE. When these three regions were excluded, RMSE decreased by 7.7\% and 4.6\%, respectively.

Relative to persistence, the median regional reductions in RMSE were 2.2\% and 9.8\%, respectively. In the Cordillera Administrative Region, the four-week-ahead RMSE decreased from 349.90 to 224.49 cases. However, the highest weekly count in 2024 was 2,545 cases in week 33, for which the Bayesian spline model predicted 1,798 cases. The highest predicted count occurred four weeks later, when the observed count had decreased to 1,198 (Figure~\ref{fig:series}).

\clearpage

\subsection{Predicted counts following a change in weekly cases}\label{sec:shape}

\begin{figure}[!htb]
\centering
\includegraphics[width=150mm]{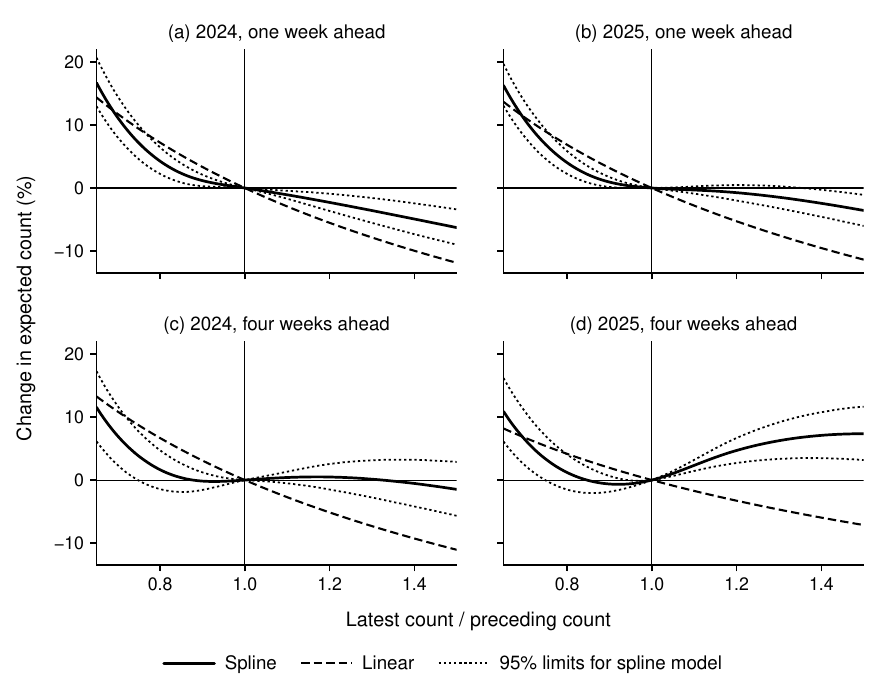}
\caption{Estimated change in the expected number of cases and pointwise 95\% posterior limits.}
\label{fig:effect}
\end{figure}

The sequences \(100,100,100,100\) and \(80,80,80,100\) have the same latest count but differ in \(g_0\) in equation~\eqref{eq:changes}. To isolate this difference, the latest count was fixed at 100 and the three earlier counts were assigned a common value. Let \(u\) denote the ratio of the latest count to the preceding count. The percentage change in the expected count relative to four consecutive counts of 100 was calculated as
\[
  100\left[
  \exp\left\{ f_0\bigl((\log u-m_0)/s_0\bigr)
              - f_0\bigl(-m_0/s_0\bigr)\right\}-1\right],
\]
where \(m_0\) and \(s_0\) denote the training mean and standard deviation of \(g_0\), respectively. The percentage change was calculated for each posterior draw. Since the region and forecast week were held constant, their corresponding terms cancel. The intervals in Figure~\ref{fig:effect} describe uncertainty in the estimated percentage change in the conditional mean.

For \(80,80,80,100\), \(u=1.25\). For the four-week-ahead forecasts in 2025, the median change was \(-3.99\%\) for the linear model and \(+5.57\%\) for the spline model (95\% posterior interval, \(3.10\%\) to \(8.03\%\)). For \(125,125,125,100\), the ratio was \(1/1.25\) and the spline estimate was \(+1.20\%\) (\(-1.51\%\) to \(4.06\%\)). Thus, opposite changes of equal magnitude in the log count resulted in different estimates of the percentage change in expected cases.

For the same increase from 80 to 100 cases, the estimated change for the 2024 four-week-ahead spline model was \(+0.36\%\) (\(-2.11\%\) to \(2.92\%\)). Only 11 observations in the corresponding 2025 training sample had \(g_0\) within 0.05 of \(\log(1.25)\), both earlier log changes within 0.10 of zero and \(L\) within 0.50 of \(\log(100)\). The spline was estimated using observations across a wider range of case counts. The example illustrates the fitted relationship and does not establish causality.

\clearpage
\subsection{Accuracy of standalone and combined forecasts}\label{sec:learnerresults}

For predictions four weeks in advance, RMSE was 205.04 cases for the TCN using 12 weeks of counts and 204.56 cases for the Bayesian spline model (Table~\ref{tab:learn}). The difference of 0.48 case had a central 95\% range of \([-15.18,13.02]\) cases for eight-week blocks. The TCN had a lower RMSE in eight regions. Using four weekly counts decreased RMSE to 200.10 cases for the TCN and from 209.51 to 197.04 cases for the GRU.

\begin{table}[!htb]
\centering\small
\caption{RMSE in cases for the standalone, averaged and corrected forecasts, 2024--2025.}
\label{tab:learn}
\setlength{\tabcolsep}{5pt}
\begin{tabular}{@{}lrrrrrrr@{}}
\toprule
&&\multicolumn{3}{c}{One week in advance}&\multicolumn{3}{c}{Four weeks in advance}\\
\cmidrule(lr){3-5}\cmidrule(l){6-8}
Model & Weeks & Direct & Average & Corrected & Direct & Average & Corrected\\
\midrule
XGBoost & 4 & 114.71 & 109.73 & 113.69 & 210.51 & 200.59 & 208.99 \\
 & 12 & 111.17 & 108.36 & 113.37 & 207.34 & 199.59 & 209.08 \\
\midrule
MLP & 4 & 119.97 & 112.75 & 113.29 & 208.94 & 202.87 & 254.56 \\
 & 12 & 112.32 & 109.15 & 113.44 & 204.98 & 201.03 & 251.40 \\
\midrule
GRU & 4 & 125.30 & 115.40 & 118.52 & 197.04 & 197.44 & 270.20 \\
 & 12 & 124.87 & 115.32 & 116.97 & 209.51 & 202.66 & 274.55 \\
\midrule
LSTM & 4 & 115.19 & 110.81 & 121.34 & 202.97 & 200.87 & 243.06 \\
 & 12 & 121.61 & 113.75 & 115.31 & 204.03 & 201.47 & 245.09 \\
\midrule
TCN & 4 & 112.53 & 109.31 & 114.25 & 200.10 & 199.06 & 236.86 \\
 & 12 & 113.56 & 109.06 & 114.37 & 205.04 & 200.34 & 239.59 \\
\bottomrule
\end{tabular}
\par\smallskip
\begin{minipage}{.93\linewidth}\footnotesize
\emph{Weeks} denotes the number of previous weekly counts. \emph{Direct}, \emph{Average} and \emph{Corrected} correspond to \(D\), \(A\) and \(C\) in equation~\eqref{eq:ml}. Each entry is based on 1,890 forecasts. The RMSEs of the Bayesian spline model were 111.31 and 204.56 cases, respectively.
\end{minipage}
\end{table}

Among the ten standalone specifications, the GRU using four weekly counts had the lowest RMSE four weeks in advance and the highest one week in advance. For predictions four weeks in advance, RMSE was lower than that of the spline model in 14 regions. The pooled difference was \(-7.52\) cases, with a 95\% range of \([-15.15,1.59]\) for eight-week blocks. The GRU underestimated counts by 34.88 cases on average, compared with 16.63 for the spline model.

At one week, six averages had a lower RMSE than the spline model. The lowest RMSE was 108.36 cases for the average of the spline and XGBoost forecasts, with 12 weekly counts used for XGBoost. At four weeks, all ten averages had a lower RMSE than the spline model and nine had a lower RMSE than both constituent models. None of the estimated corrections reduced RMSE relative to the spline model at either forecast interval.

\subsection{Differences in forecast errors after averaging}\label{sec:averaging}

\begin{figure}[!htb]
\centering
\includegraphics[width=146mm]{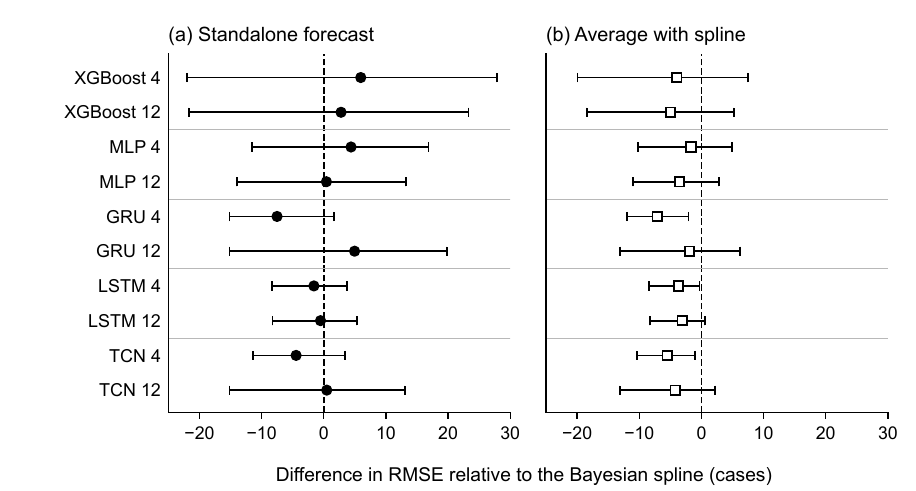}
\caption{Four-week RMSE differences and 95\% ranges. Model labels give the history in weeks.}
\label{fig:pairedml}
\end{figure}

With eight-week blocks, all ten 95\% ranges for the difference in RMSE between standalone and Bayesian spline forecasts made four weeks in advance included zero (Figure~\ref{fig:pairedml}a). For the averages, the ranges were entirely below zero for the GRU, LSTM and TCN using four weeks of counts (Figure~\ref{fig:pairedml}b). All ten ranges included zero when each average was compared with the corresponding machine learning model.

Averaging the spline and GRU forecasts based on four weeks of counts reduced RMSE relative to the spline model in 15 regions. The pooled difference was \(-7.12\) cases, with a 95\% range of \([-11.94,-2.10]\). Relative to the GRU, RMSE increased by 0.40 case, with a range of \([-4.44,4.34]\).

Let \(e_B=B-Y\) and \(e_D=D-Y\) denote the errors of the two forecasts. The squared error of their average satisfies
\begin{equation}
 (A-Y)^2=\frac{e_B^2+e_D^2}{2}-\frac{(B-D)^2}{4}.
 \label{eq:averaging}
\end{equation}
The errors of the spline model and the GRU using four weeks of counts had a correlation of 0.94. The mean of the last term in equation~\eqref{eq:averaging} was 1,350.95 squared cases. This reduction was smaller than half the difference in mean squared errors. The average consequently had a slightly higher RMSE than the GRU.

\section{Contribution of weekly case counts to monthly forecasts}\label{sec:months}

Dayama and Kameshwaran \cite{Dayama2013} used four-week totals. The present study used DOH calendar-month totals for 2021--2022 \cite{DOHmA} and 2023--2025 \cite{DOHmB}. The monthly records and regional weather series were prepared for an earlier study by Clarenz B. Magsakay and Ariane Joy R. Sombrito on monthly dengue forecasting in 17 Philippine regions. The present study retained all 18 DOH regions to match the weekly series.

Annual totals agreed in 86 of 90 comparisons. The exceptions were BARMM and \mbox{SOCCSKSARGEN} in 2021 and 2022. Week 1 was assumed to end on the first Saturday on or after 4 January. In all 594 comparisons for January--November of 2023--2025, cumulative monthly counts were between the cumulative weekly counts immediately before and after month end. Release dates were unavailable.

The monthly spline model was fitted annually using REML. Equation~\eqref{eq:predictor} was adapted to use the preceding four monthly means of daily counts, a 12-month cycle and an additional offset for the log number of days in the target month. For the last week \(w\) ending before that month, a five-knot cubic spline was fitted to the log ratio of consecutive two-week totals,
\begin{equation}
Z_{rw}=\log\!\left(\frac{Y_{rw}+Y_{r,w-1}}{Y_{r,w-2}+Y_{r,w-3}}\right).
\label{eq:fortnight}
\end{equation}
The 2024 and 2025 models used 574 and 790 observations, respectively. Both series were assumed available at month end. The reference forecast was the preceding daily mean multiplied by the number of days in the target month.

\clearpage
\subsection{Differences between weekly and monthly changes in reported cases}\label{sec:directions}

\begin{figure}[!htb]
\centering
\includegraphics[width=150mm]{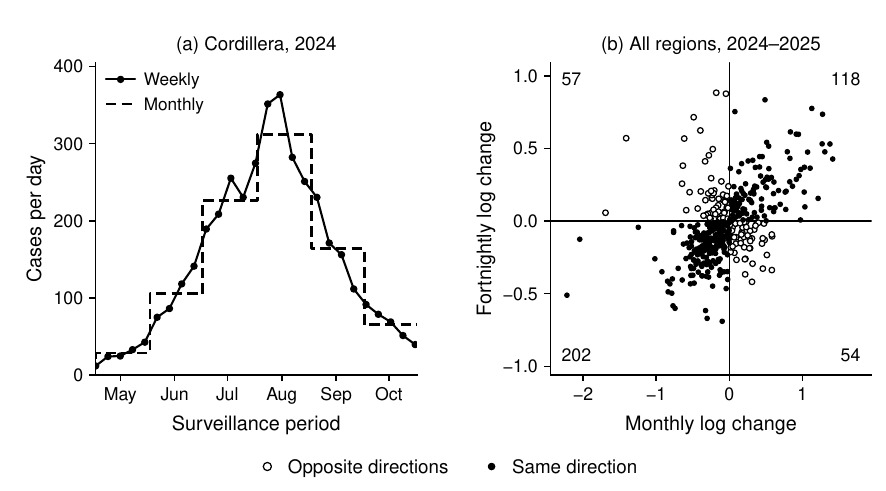}
\caption{Weekly and monthly trends in reported cases. Panel (b) gives the number of region--months in each quadrant.}
\label{fig:timing}
\end{figure}

In the Cordillera Administrative Region, the number of reported cases decreased from 5,006 in weeks 32--33 of 2024 to 3,733 in weeks 34--35 (Figure~\ref{fig:timing}a). The inclusion of \(Z_{rw}\) decreased the September forecast from 7,291 to 6,519 cases. Both forecasts exceeded the observed count of 4,910. Across the 18 regions, the two-week total and the monthly mean number of cases per day changed in opposite directions in 111 of 431 comparisons after excluding one tie (Figure~\ref{fig:timing}b).

When the mean daily count for the month increased and the two-week total decreased, the daily mean for the following month decreased in 35 of 54 observations. The inclusion of \(Z_{rw}\) reduced RMSE from 1,045.85 to 978.59 cases. When the mean daily count for the month decreased and the two-week total increased, the following month's daily mean increased in 27 of 57 observations. In this group, RMSE increased from 551.57 to 577.72 cases. For the 320 observations with changes in the same direction, RMSE decreased from 713.76 to 665.11 cases.

\begin{table}[!htb]
\centering\small
\caption{Forecast errors for the following calendar month across 18 regions, in cases.}
\label{tab:timescale}
\setlength{\tabcolsep}{6pt}
\begin{tabular}{@{}lrrrr@{}}
\toprule
&\multicolumn{3}{c}{RMSE}&MAE\\
\cmidrule(lr){2-4}\cmidrule(l){5-5}
Predictors & 2024 & 2025 & Pooled & Pooled\\
\midrule
Previous daily mean & 1147.81 & 818.54 & 996.86 & 558.10 \\
Monthly history & 860.39 & 607.05 & 744.57 & 427.90 \\
Weekly change \(Z\), linear term & 816.74 & 591.93 & 713.25 & 417.14 \\
Weekly change \(Z\), spline term & 803.81 & 580.59 & 701.14 & 402.41 \\
Spline for \(Z\) ending one week earlier & 856.20 & 594.21 & 736.94 & 419.46 \\
Local and other regional changes & 728.62 & 615.80 & 674.57 & 379.24 \\
\bottomrule
\end{tabular}
\end{table}

Relative to the model using monthly observations alone, the inclusion of \(Z_{rw}\) reduced RMSE by 5.83\% across the 432 forecasts (Table~\ref{tab:timescale}). Reductions were observed in 15 regions and 17 months. RMSE decreased by 19.8\% in Eastern Visayas and increased by 7.5\% in Davao. When the weekly observations ended seven days earlier, the reduction after refitting was 1.03\%. Using the latest weekly observations, the reduction was 3.93\% after excluding BARMM and SOCCSKSARGEN and 6.28\% when only March--December was evaluated.

\clearpage
\subsection{Contribution of the total and the sequence of weekly case counts}

Since the last four completed weeks may differ from the preceding calendar month, the more recent 28-day total may itself improve the monthly forecast. To distinguish this information from the change between the two consecutive two-week periods, let \(\bar Y_{r}\) denote the mean daily count for the preceding month in region \(r\). A five-knot cubic spline was fitted to
\[
 V_{rw}=\log\!\left(\frac{\sum_{j=0}^{3}Y_{r,w-j}}{28\bar Y_{r}}\right).
\]
Interchanging the two-week totals leaves \(V_{rw}\) unchanged while reversing the sign of \(Z_{rw}\) in equation~\eqref{eq:fortnight}. Both variables were included separately and jointly using the same monthly predictors and training observations.

\begin{table}[!htb]
\centering\small
\caption{Differences in monthly RMSE by weekly predictor and version of the monthly data.}
\label{tab:timing}
\setlength{\tabcolsep}{4.5pt}
\begin{tabular}{@{}lrrrr@{}}
\toprule
Comparison & Initial & Revised & Difference & 95\% range\\
\midrule
Add \(V\) to monthly counts & 744.57 & 747.97 & +3.39 & \([-43.91,63.86]\) \\
Add \(Z\) to counts and \(V\) & 747.97 & 715.95 & -32.02 & \([-55.88,0.21]\) \\
Add \(V\) to counts and \(Z\) & 701.14 & 715.95 & +14.80 & \([-24.57,63.18]\) \\
Use the latest week for \(Z\) & 736.94 & 701.14 & -35.80 & \([-70.64,3.52]\) \\
\midrule
Earlier counts throughout & 783.84 & 724.21 & -59.63 & \([-99.49,-14.22]\) \\
Earlier inputs, later outcomes & 749.86 & 704.55 & -45.30 & \([-81.87,1.50]\) \\
Later counts throughout & 748.60 & 700.65 & -47.95 & \([-83.42,-5.38]\) \\
\bottomrule
\end{tabular}
\par\smallskip
\begin{minipage}{.94\linewidth}\footnotesize
The first four comparisons used 432 forecasts. Updating the weekly data advanced the end of the observation period by seven days. The last three comparisons used 378 common observations before and after adding \(Z\) to the monthly model. Differences in cases were calculated before rounding. Ranges were based on 20,000 paired samples of three-month blocks.
\end{minipage}
\end{table}

Adding \(V_{rw}\) alone increased RMSE by 3.39 cases, while the subsequent inclusion of \(Z_{rw}\) reduced RMSE by 32.02 cases (Table~\ref{tab:timing}). The 95\% range for the latter difference included zero for three-month blocks and was \([-54.44,-1.98]\) for six-month blocks. Using the most recent weekly counts instead of those available seven days earlier reduced RMSE in 17 regions. The pooled difference was \(-35.80\) cases, with a six-month block range of \([-66.72,2.15]\). The monthly observations were held constant in this comparison.

\subsection{Revisions to monthly counts and model specification}

The two DOH extracts \cite{DOHmA,DOHmB} differed in 269 of the 594 regional monthly counts common to both versions from January 2023 to September 2025. The earlier counts were substituted for the monthly training observations and predictors wherever available, while the weekly counts were retained. For the 21 common evaluation months, including \(Z\) reduced RMSE by 7.61\% using the earlier version and 6.41\% using the later version. The reduction was 6.04\% when earlier inputs were evaluated against later counts. Neither version provided the original sequence of notifications.

For all 432 forecasts, the paired 95\% ranges for the difference in RMSE after including \(Z\) were \([-76.53,-5.19]\) and \([-71.64,-6.89]\) cases for three- and six-month blocks, respectively. Comparing the spline and linear terms for \(Z\) resulted in a three-month range of \([-32.47,6.13]\). When a second annual harmonic with regional deviations was included, adding \(Z\) reduced RMSE from 757.27 to 724.14 cases.

\clearpage
\section{Weather variables and regional trends in reported cases}\label{sec:weather}

\subsection{Changes in reported dengue cases in other regions}

A cubic spline was fitted to the median change in two-week totals for the other regions with complete data. Monthly RMSE decreased from 803.81 to 728.62 cases in 2024 but increased from 580.59 to 615.80 in 2025 (Table~\ref{tab:timescale}). In the weekly REML models, RMSE increased from 111.22 to 111.77 cases at one week and from 204.61 to 207.84 at four weeks. Similar changes may reflect common seasonal patterns or reporting practices and do not establish transmission between regions.

\subsection{Inclusion of weather variables in monthly forecasts}

The 17 regions used for weather data matched the corresponding groups of provincial polygons in GADM version 4.1 \cite{GADM41}. To account for the redistribution of provinces, Western Visayas, Central Visayas and the Negros Island Region were excluded from the case series, leaving 15 comparable regions (Table~\ref{tab:weather}). Grid centers within each region were weighted by the cosine of latitude. Since the National Capital Region (NCR) contained no MERRA-2 grid center, the one nearest to a representative point within the NCR was used.

Hourly MERRA-2 air temperature (K) and specific humidity (\(\mathrm{kg\,kg^{-1}}\)) at 2~m were averaged by day \cite{MERRA}. Daily IMERG Final V07B rainfall was summed in millimeters \cite{IMERG}. Eight-day MODIS daytime land surface temperatures (K) were weighted by the number of days covered in each month \cite{MODIS}. Based on assumed release dates, the linear predictors were mean air temperature and specific humidity two months before the target month, mean land surface temperature three months before and total rainfall five months before. Anomalies were deviations from the regional mean for each calendar month from 2016 through the last training observation for each variable.

\begin{table}[!htb]
\centering\small
\caption{Monthly forecast errors for 360 observations in 15 regions, in cases.}
\label{tab:weather}
\setlength{\tabcolsep}{5.7pt}
\begin{tabular}{@{}lrrrr@{}}
\toprule
&\multicolumn{3}{c}{RMSE}&MAE\\
\cmidrule(lr){2-4}\cmidrule(l){5-5}
Predictors & 2024 & 2025 & Pooled & Pooled\\
\midrule
Monthly history & 817.55 & 642.12 & 735.08 & 424.62 \\
Monthly history and weather & 772.28 & 617.57 & 699.22 & 400.82 \\
Monthly and weekly history & 752.06 & 612.59 & 685.88 & 398.45 \\
Both histories and weather & 708.20 & 582.07 & 648.21 & 372.89 \\
Both histories and anomalies & 707.61 & 618.05 & 664.34 & 391.38 \\
\midrule
Both histories and seasonal means & 753.56 & 611.55 & 686.24 & 394.42 \\
Both histories, means and anomalies & 686.21 & 656.57 & 671.56 & 387.60 \\
Weather without air temperature & 738.39 & 586.46 & 666.77 & 384.93 \\
Weather without specific humidity & 695.00 & 571.78 & 636.38 & 369.78 \\
Weather without surface temperature & 703.27 & 573.53 & 641.69 & 373.81 \\
Weather without rainfall & 707.27 & 609.75 & 660.31 & 375.76 \\
\bottomrule
\end{tabular}
\par\smallskip
\begin{minipage}{.90\linewidth}\footnotesize
Rows below the line present supplementary comparisons. When one weather variable was excluded, both case series and the three remaining weather variables were retained.
\end{minipage}
\end{table}

Adding weather variables to monthly and weekly counts reduced RMSE by 5.49\% across all 15 regions, with reductions in 12. The 95\% range for the difference using three-month blocks was \([-119.26,55.24]\) cases. Anomalies yielded a smaller reduction and increased RMSE in 2025. Excluding air temperature or rainfall increased RMSE, while excluding specific humidity or land surface temperature decreased it. All four ranges included zero. Adding the weekly change to monthly counts and weather reduced RMSE by 7.29\%, with a 95\% range of \([-83.17,-16.21]\) cases.

\clearpage
\subsection{Inclusion of weather variables in weekly forecasts}\label{sec:weeklyweather}

Daily regional weather data were aggregated over 28-day periods. Aggregating the same data by calendar month reproduced 2,040 monthly values each for air temperature and specific humidity and 1,989 rainfall totals. Since the rainfall series ended on 30 September 2025, the analysis was restricted to 91 target weeks through week 39 of 2025. The weekly spline models were fitted using REML for the same 15 regions, resulting in 1,365 forecasts at each forecast interval.

Mean air temperature, mean specific humidity and total rainfall for the 28 days ending with the latest week of case counts were included as linear predictors. This retrospective comparison assumed immediate access to the final weather estimates. MERRA-2 data are generally released around the middle of the following month \cite{merraRelease}, while IMERG Final data are typically released three and a half months after the observation month \cite{imergRelease}. Since actual release dates were unavailable, the models were also fitted using 28-day periods ending eight weeks earlier for air temperature and specific humidity and 20 weeks earlier for rainfall.

\begin{table}[!htb]
\centering\small
\caption{Weekly RMSE with and without weather variables under alternative seasonal specifications.}
\label{tab:weeklyweather}
\setlength{\tabcolsep}{4pt}
\begin{tabular}{@{}clrrrr@{}}
\toprule
\(k\) & Predictor added & Initial RMSE & Revised RMSE & Difference & 95\% range\\
\midrule
1 & Recent weather & 112.64 & 108.33 & -4.32 & \([-7.63,-1.33]\) \\
 & Deviations from seasonal means & 112.64 & 110.91 & -1.73 & \([-3.99,0.77]\) \\
 & Earlier weather data & 112.64 & 109.36 & -3.29 & \([-7.30,-0.26]\) \\
 & Seasonal means & 112.64 & 112.80 & +0.16 & \([-2.52,2.91]\) \\
 & Deviations added to means & 112.80 & 109.41 & -3.39 & \([-6.19,-0.55]\) \\
 & Weather, two harmonics & 111.78 & 108.78 & -3.00 & \([-5.46,-0.30]\) \\
\midrule
4 & Recent weather & 197.14 & 182.46 & -14.68 & \([-28.27,-1.74]\) \\
 & Deviations from seasonal means & 197.14 & 204.45 & +7.31 & \([-1.57,15.74]\) \\
 & Earlier weather data & 197.14 & 187.57 & -9.57 & \([-20.23,0.01]\) \\
 & Seasonal means & 197.14 & 188.98 & -8.17 & \([-24.70,7.44]\) \\
 & Deviations added to means & 188.98 & 185.74 & -3.24 & \([-9.28,3.00]\) \\
 & Weather, two harmonics & 188.75 & 184.12 & -4.64 & \([-12.84,3.92]\) \\
\bottomrule
\end{tabular}
\par\smallskip
\begin{minipage}{.95\linewidth}\footnotesize
All models included previous case counts. For each forecast interval, the first four rows used the same reference model. The fifth added deviations to seasonal means and the sixth added weather variables to a model with two seasonal harmonics. Differences in cases were calculated before rounding. The 95\% ranges were based on 20,000 paired samples of eight-week blocks.
\end{minipage}
\end{table}

Regional seasonal means were estimated from the daily observations for 2015--2020 by calendar day using a centered 31-day moving average. The values for 29 February were interpolated. Deviations from the seasonal means were aggregated over the same 28-day periods. The last three comparisons for each forecast interval in Table~\ref{tab:weeklyweather} were conducted after evaluating the model with deviations alone.

Including the three recent weather variables reduced RMSE by 3.83\% for forecasts made one week in advance and by 7.45\% for those made four weeks in advance. Reductions were observed in both years and in 14 and 13 regions, respectively. The 95\% ranges using 13-week blocks were \([-7.39,-1.27]\) and \([-29.70,-0.82]\) cases. Using deviations alone increased four-week-ahead RMSE. Adding a second harmonic allowed the model to account for semiannual as well as annual variation in each region. Under this specification, the inclusion of weather variables reduced RMSE by 2.46\%. The corresponding eight-week block range included zero.

\clearpage
\subsection{Weather variables in the machine learning models}\label{sec:learnweather}

For the same 15 regions and 91 target weeks, each machine learning model was refitted using 12 weekly counts, regional indicators and annual seasonal terms. These forecasts were compared with those obtained by adding air temperature, specific humidity and rainfall for either the recent or the earlier periods defined in Section~\ref{sec:weeklyweather}. The weather variables were standardized using each estimation sample. The spline model fitted using REML retained its four most recent counts. Comparisons of the contribution of weather variables were therefore made within each model.

\begin{table}[!htb]
\centering\small
\caption{Weekly RMSE by model and period of weather observation across 15 regions.}
\label{tab:wxlearn}
\setlength{\tabcolsep}{6pt}
\begin{tabular}{@{}lrrrrrr@{}}
\toprule
&\multicolumn{3}{c}{One week in advance}&\multicolumn{3}{c}{Four weeks in advance}\\
\cmidrule(lr){2-4}\cmidrule(l){5-7}
Model & No weather & Recent & Earlier & No weather & Recent & Earlier\\
\midrule
REML spline & 112.64 & 108.33 & 109.36 & 197.14 & 182.46 & 187.57 \\
\midrule
XGBoost & 114.78 & 114.46 & 114.29 & 190.78 & 190.79 & 194.84 \\
MLP & 116.71 & 111.64 & 114.10 & 194.13 & 191.06 & 192.38 \\
GRU & 116.60 & 122.53 & 115.72 & 191.38 & 188.62 & 184.16 \\
LSTM & 112.32 & 123.56 & 123.93 & 196.88 & 189.41 & 185.38 \\
TCN & 108.83 & 106.32 & 120.65 & 197.59 & 197.01 & 186.31 \\
\bottomrule
\end{tabular}
\par\smallskip
\begin{minipage}{.93\linewidth}\footnotesize
Each entry is based on 1,365 forecasts. Recent weather observations ended in the latest week of reported cases. Earlier observations ended eight weeks earlier for air temperature and specific humidity and 20 weeks earlier for rainfall. All weather observations were final estimates.
\end{minipage}
\end{table}

For forecasts made four weeks in advance, including recent weather observations decreased RMSE for four of the five machine learning models (Table~\ref{tab:wxlearn}). The largest decrease among these models was observed for the LSTM, from 196.88 to 189.41 cases. For the same model, RMSE increased from 112.32 to 123.56 cases one week in advance. The use of earlier weather observations decreased four-week RMSE to 185.38 cases for the LSTM and 184.16 cases for the GRU. The corresponding RMSE for the spline model was 187.57 cases.

The TCN had the lowest one-week RMSE among the six models when the most recent weather observations were included. When earlier weather observations were used, its RMSE increased from 106.32 to 120.65 cases at one week and decreased from 197.01 to 186.31 cases at four weeks. The direction of the difference therefore depended on the forecast interval even when the regional coverage and weather variables were held constant.

\clearpage
\section{Reversals in dengue case trends and early warning}\label{sec:warning}
\subsection{Prediction of reversals in monthly dengue case counts}\label{sec:reversals}

An upturn was defined as an increase in the mean daily count for a given month following a decrease in the preceding month. A downturn was defined as a decrease following an increase. In this supplementary analysis, the predicted daily mean was compared with the observed mean for the preceding month. Since reversals were defined using the monthly series, the observation with equal two-week totals was retained. The original forecasts were used.

\begin{table}[!htb]
\centering\small
\caption{Predicted and observed reversals in the monthly mean number of cases per day.}
\label{tab:turns}
\setlength{\tabcolsep}{5.7pt}
\begin{tabular}{@{}llrrrrrr@{}}
\toprule
& & \multicolumn{2}{c}{Region--months} & \multicolumn{2}{c}{Monthly only} &
\multicolumn{2}{c}{With weekly data}\\
\cmidrule(lr){3-4}\cmidrule(lr){5-6}\cmidrule(l){7-8}
Reversal & Year & Eligible & Observed & Correct & False & Correct & False\\
\midrule
Upturn & 2024 & 121 & 31 & 18 & 31 & 17 & 30 \\
Upturn & 2025 & 139 & 41 & 21 & 42 & 23 & 32 \\
Upturn & Pooled & 260 & 72 & 39 & 73 & 40 & 62 \\
\midrule
Downturn & 2024 & 95 & 34 & 23 & 13 & 24 & 12 \\
Downturn & 2025 & 77 & 39 & 20 & 5 & 19 & 5 \\
Downturn & Pooled & 172 & 73 & 43 & 18 & 43 & 17 \\
\bottomrule
\end{tabular}
\par\smallskip
\begin{minipage}{.90\linewidth}\footnotesize
Months following a decrease were eligible for an upturn, while those following an increase were eligible for a downturn. False predictions refer to reversals that did not occur.
\end{minipage}
\end{table}

The monthly model correctly predicted 39 of 72 upturns and made 73 false predictions (Table~\ref{tab:turns}). Including the weekly change increased the number of correct predictions to 40 and decreased the number of false predictions to 62. Precision increased from 34.8\% to 39.2\%. Ten of the 11 fewer false predictions occurred in 2025. Both models correctly predicted 43 of 73 downturns.

When both the predicted and observed increases were required to exceed 10\% of the preceding daily mean, 48 of the same 260 observations met the observed criterion. Both models anticipated 23 increases, with 42 and 33 false predictions, respectively. At 20\%, the models anticipated 11 and 12 of 38 increases, with 21 and 17 false predictions. These percentages describe the magnitude of the increase.

\subsection{Definition of sustained high dengue case counts}

The number of reported cases may increase while remaining relatively low. To identify sustained high counts, the regional threshold \(H_r\) was set at the 90th percentile of the weekly counts for 2021--2023 using linear interpolation between order statistics. An episode was considered to have started in week \(s\) if
\[
  \max(Y_{r,s-2},Y_{r,s-1})\le H_r
       \quad\text{and}\quad
  \min(Y_{rs},Y_{r,s+1})>H_r.
\]
Two weeks at or below the threshold had to be followed by two weeks above it. The second week above the threshold confirmed the onset retrospectively. This study definition differs from a DOH outbreak declaration. The reference period and threshold can affect which episodes are identified \cite{Brady2015,Eligado2026}.

Thresholds ranged from 54 cases in Bicol to 1,219.5 in Central Luzon. Of the 1,890 observations, 584 (30.9\%) exceeded their regional thresholds and accounted for 463,268 of 722,511 cases (64.1\%) and 1,592 of 2,658 deaths (59.9\%). These totals included isolated weeks above the threshold. Deaths were aggregated by the morbidity week indicated in the DOH workbook. The dates of death and the intervals between the onset of illness and death were unavailable.

\clearpage
\subsection{Forecast accuracy before and during periods of high case counts}

For each Bayesian forecast, the probability that the weekly count would exceed \(H_r\) was estimated by averaging the corresponding negative binomial probabilities over the posterior draws. The Brier score for the target week was calculated as
\[
 B_k=\frac{1}{n}\sum_{r,t}
    \left[\widehat{\Pr}(Y_{rt}>H_r\mid\mathcal I_{t-k})
                -\mathbf{1}\{Y_{rt}>H_r\}\right]^2,
\]
where \(\mathcal I_{t-k}\) denotes the information available through week \(t-k\). Campbell et al.~\cite{Campbell2026} also used the Brier score to evaluate the predicted probabilities of exceeding a threshold. Lower scores indicate more accurate probability estimates. Since counts may exceed the threshold for several consecutive weeks, the score also reflects the accuracy with which continued high counts were predicted.

The use of splines reduced the Brier score from 0.0558 to 0.0472 at one week and from 0.1001 to 0.0935 at four weeks. Reductions were observed in both years. Based on 20,000 paired samples of 13-week blocks, the 95\% ranges for the differences between the spline and linear models were \([-0.0136,-0.0043]\) and \([-0.0137,-0.0008]\), respectively.

\begin{table}[!htb]
\centering\small
\caption{Forecast accuracy according to the latest observed count relative to the regional threshold.}
\label{tab:origin}
\setlength{\tabcolsep}{5.4pt}
\begin{tabular}{@{}clrrrrrr@{}}
\toprule
&& &\multicolumn{2}{c}{RMSE}& &\multicolumn{2}{c}{Brier score}\\
\cmidrule(lr){4-5}\cmidrule(l){7-8}
\(k\) & Latest count & \(n\) & Linear & Spline & Share (\%) & Linear & Spline\\
\midrule
1 & At or below & 1,304 & 71.80 & 68.01 & 12.4 & 0.0422 & 0.0345 \\
 & Above & 586 & 194.95 & 172.24 & 87.6 & 0.0860 & 0.0756 \\
\midrule
4 & At or below & 1,299 & 135.99 & 130.25 & 20.4 & 0.0784 & 0.0733 \\
 & Above & 591 & 331.14 & 310.69 & 79.6 & 0.1477 & 0.1379 \\
\bottomrule
\end{tabular}
\par\smallskip
\begin{minipage}{.91\linewidth}\footnotesize
The share represents the percentage of the net reduction in SSE attributable to each group. Observations were classified using the latest count available when the forecast was made.
\end{minipage}
\end{table}

Of the 1,890 forecasts made four weeks in advance, 591 (31.3\%) were made when the most recent count already exceeded the regional threshold. These observations accounted for 79.6\% of the reduction in SSE associated with the use of splines (Table~\ref{tab:origin}). For forecasts made one week in advance, the corresponding proportion was 87.6\%. The reductions in RMSE were considerably smaller when the latest count was at or below the threshold.

Replacing the spline forecast with the GRU forecast based on four weekly counts decreased four-week RMSE from 130.25 to 122.16 cases at or below \(H_r\) and from 310.69 to 302.25 cases above \(H_r\). The latter observations accounted for 53.5\% of this reduction in SSE.

\subsection{Criteria for issuing and evaluating warnings}

A warning was issued in week \(u\) if the latest count \(Y_{ru}\) was at or below \(H_r\) and the predicted mean for week \(u+k\) exceeded \(H_r\). Under this rule, the persistence model cannot issue a warning. For comparison, a linear trend forecast was obtained by extrapolating the average weekly change over the four most recent observations,
\[
 \widehat Y^{\,T}_{r,u+k}=\max\{0,\,Y_{ru}+k(Y_{ru}-Y_{r,u-3})/3\}.
\]
For both one- and four-week-ahead forecasts, a warning was classified as correct if an episode started within the following four weeks. Repeated warnings were counted separately. Each episode was counted only once, and the warning lead time was measured from the earliest correct warning to the start of the episode.

\clearpage
\subsection{Episodes anticipated, warning lead time and false warnings}

Of the 1,800 regional weekly observations from week 1 of 2024 through week 48 of 2025, 1,218 were eligible for a warning. Each warning required four weeks of follow-up for onset and one additional week for confirmation. All observed onsets were used to verify warnings. The assessment of episode detection was restricted to the 31 onsets with four preceding weeks available for warnings, from week 5 of 2024 through week 49 of 2025.

\begin{table}[!htb]
\centering\small
\caption{Early warning performance using the regional 90th percentile as the threshold.}
\label{tab:warning}
\setlength{\tabcolsep}{5.3pt}
\begin{tabular}{@{}clrrrrrr@{}}
\toprule
& &\multicolumn{3}{c}{Episodes (31)}&\multicolumn{3}{c}{Warnings}\\
\cmidrule(lr){3-5}\cmidrule(l){6-8}
\(k\)& Model & Detected & Missed & Early & Issued & False & Precision (\%)\\
\midrule
1 & Linear & 2 & 29 & 1 & 25 & 22 & 12.0 \\
 & Spline & 6 & 25 & 1 & 21 & 15 & 28.6 \\
 & Trend & 16 & 15 & 3 & 25 & 9 & 64.0 \\
\midrule
4 & Linear & 12 & 19 & 7 & 60 & 34 & 43.3 \\
 & Spline & 17 & 14 & 9 & 56 & 23 & 58.9 \\
 & Trend & 25 & 6 & 21 & 105 & 54 & 48.6 \\
\bottomrule
\end{tabular}
\par\smallskip
\begin{minipage}{.92\linewidth}\footnotesize
Early detections refer to episodes anticipated at least two weeks before onset. Precision was the percentage of warnings followed by an onset within four weeks. The number of weeks between the forecast date and the target week may differ from the warning lead time.
\end{minipage}
\end{table}

For forecasts made four weeks in advance, the 33 correct warnings issued by the Bayesian spline model corresponded to 17 distinct episodes, including all 12 anticipated by the Bayesian linear model (Table~\ref{tab:warning}). The spline model anticipated 10 of 23 episodes in 2024 and seven of eight in 2025, with a median lead time of two weeks. The trend model anticipated 25 episodes. The spline, linear and trend models issued 23, 34 and 54 false warnings, respectively.

\begin{figure}[!htb]
\centering
\includegraphics[width=143mm]{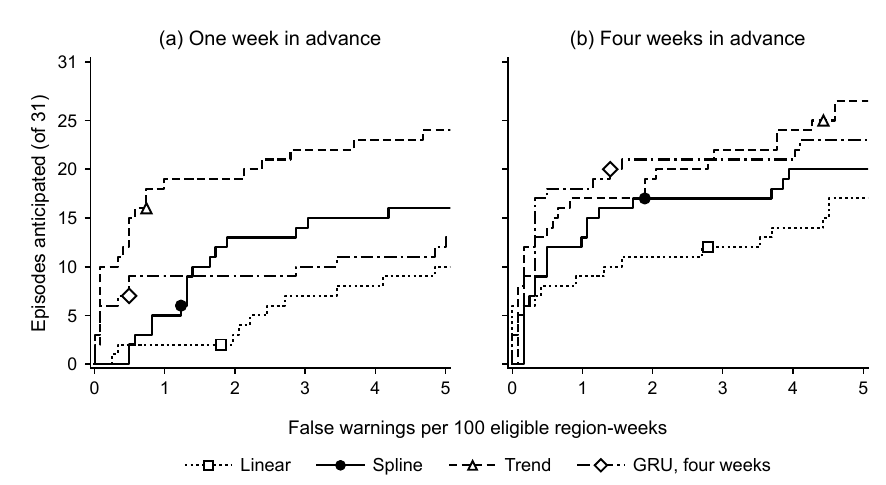}
\caption{Episodes anticipated and false warnings. Symbols indicate the original warning rule.}
\label{fig:tradeoff}
\end{figure}

The ratio of the predicted count to the regional threshold required to issue a warning was varied (Figure~\ref{fig:tradeoff}). With at most two false warnings per 100 eligible weeks, the four-week-ahead linear, spline and trend models anticipated a maximum of 11, 17 and 19 episodes, respectively. These maxima were determined using the same observations on which the warning rules were evaluated.

\clearpage
\subsection{Early warning performance of the standalone and combined forecasts}\label{sec:mlwarn}

The GRU and the TCN were fitted using four and 12 weeks of counts, respectively, for this comparison. Each model anticipated 20 episodes, including 13 at least two weeks before onset. The GRU issued 17 false warnings, compared with 47 for the TCN (Table~\ref{tab:learnevents}). Relative to the GRU, averaging its forecast with that of the spline model decreased the number of false warnings by three, while the number of episodes anticipated decreased by one. The GRU correction anticipated 28 episodes and issued 182 false warnings.

\begin{table}[!htb]
\centering\small
\caption{Episode detection and false warnings for forecasts made four weeks in advance.}
\label{tab:learnevents}
\setlength{\tabcolsep}{5.6pt}
\begin{tabular}{@{}lrrrrrrrrrr@{}}
\toprule
&&\multicolumn{3}{c}{Standalone}&\multicolumn{3}{c}{Equal average}&\multicolumn{3}{c}{Correction}\\
\cmidrule(lr){3-5}\cmidrule(lr){6-8}\cmidrule(l){9-11}
Model & Weeks & All & Early & False & All & Early & False & All & Early & False\\
\midrule
XGBoost & 4 & 14 & 9 & 31 & 15 & 8 & 17 & 22 & 16 & 79 \\
 & 12 & 14 & 7 & 31 & 16 & 8 & 19 & 22 & 16 & 79 \\
\midrule
MLP & 4 & 16 & 10 & 35 & 15 & 8 & 26 & 27 & 24 & 128 \\
 & 12 & 19 & 9 & 30 & 17 & 9 & 20 & 25 & 23 & 110 \\
\midrule
GRU & 4 & 20 & 13 & 17 & 19 & 11 & 14 & 28 & 26 & 182 \\
 & 12 & 15 & 11 & 32 & 16 & 9 & 23 & 28 & 26 & 189 \\
\midrule
LSTM & 4 & 18 & 10 & 20 & 18 & 10 & 16 & 25 & 21 & 117 \\
 & 12 & 17 & 9 & 21 & 17 & 9 & 13 & 25 & 21 & 125 \\
\midrule
TCN & 4 & 17 & 9 & 18 & 18 & 9 & 16 & 25 & 21 & 103 \\
 & 12 & 20 & 13 & 47 & 21 & 12 & 27 & 26 & 22 & 113 \\
\bottomrule
\end{tabular}
\par\smallskip
\begin{minipage}{.95\linewidth}\footnotesize
\emph{Weeks} denotes the number of previous weekly counts. \emph{All} denotes distinct episodes anticipated out of 31, \emph{Early} the subset anticipated at least two weeks before onset and \emph{False} individual false warnings across 1,218 eligible region-weeks. The corresponding counts for the Bayesian spline model were 17, 9 and 23.
\end{minipage}
\end{table}

Of the 31 episodes, 15 were anticipated by both the GRU and the spline model. The GRU anticipated five episodes missed by the spline model, in Zamboanga Peninsula, Northern Mindanao and Davao in week 24 of 2024, Eastern Visayas in week 27 and Central Visayas in week 28. The TCN using 12 weeks of counts and the trend model also anticipated these five episodes. The spline model anticipated two episodes missed by the GRU, in SOCCSKSARGEN in week 6 and Cordillera in week 23 of 2024 (Figure~\ref{fig:episodeleads}).

The two models anticipated the same seven of eight episodes in 2025. Although the GRU issued fewer false warnings overall, eight of its 17 false warnings occurred in BARMM, where the spline model issued seven. The early warning comparisons for one-week forecasts are given in Appendix~\ref{app:learning}.

\clearpage
\subsection{Comparison at specified limits on false warnings}\label{sec:limits}

For each model the minimum ratio of the forecast to \(H_r\) required to issue a warning was varied, while the definition of an episode and eligibility for a warning were held constant. A limit of two false warnings per 100 eligible region-weeks permitted 24 false warnings across the 1,218 eligible observations (Table~\ref{tab:limits}). The thresholds were varied after observing the outcomes. The resulting maxima describe the ordering of the forecasts relative to the regional thresholds and cannot be interpreted as the performance of a rule chosen in advance.

\begin{table}[!htb]
\centering\small
\caption{Episodes anticipated under the original rule and at three limits on false warnings.}
\label{tab:limits}
\setlength{\tabcolsep}{4.7pt}
\begin{tabular}{@{}lrrrrrrrrrr@{}}
\toprule
&\multicolumn{4}{c}{Original rule}&\multicolumn{2}{c}{At most 1}&\multicolumn{2}{c}{At most 2}&\multicolumn{2}{c}{At most 4}\\
\cmidrule(lr){2-5}\cmidrule(lr){6-7}\cmidrule(lr){8-9}\cmidrule(l){10-11}
Model & All & Early & False & PPV (\%) & All & Early & All & Early & All & Early\\
\midrule
Bayesian spline & 17 & 9 & 23 & 58.9 & 13 & 5 & 17 & 9 & 20 & 10 \\
TCN, 12 weeks & 20 & 13 & 47 & 45.3 & 11 & 6 & 18 & 12 & 20 & 13 \\
GRU, four weeks & 20 & 13 & 17 & 67.3 & 18 & 12 & 21 & 14 & 21 & 17 \\
Equal average & 19 & 11 & 14 & 70.8 & 18 & 10 & 19 & 12 & 23 & 17 \\
GRU correction & 28 & 26 & 182 & 28.9 & 17 & 6 & 20 & 12 & 21 & 16 \\
Linear trend & 25 & 21 & 54 & 48.6 & 17 & 5 & 19 & 12 & 24 & 18 \\
\bottomrule
\end{tabular}
\par\smallskip
\begin{minipage}{.95\linewidth}\footnotesize
Limits are false warnings per 100 eligible region-weeks. Positive predictive value (PPV) is the percentage of individual warnings followed by an onset within four weeks. The average and correction used the GRU with four weeks of case counts. All forecasts were made four weeks in advance.
\end{minipage}
\end{table}

Under the original rule, 74 of the 256 warnings issued by the corrected model preceded an onset, compared with 35 of 52 for the standalone GRU. Although the correction anticipated 28 of 31 episodes under this rule, the maximum decreased to 20 at the limit of two false warnings per 100 eligible region-weeks. The corresponding maximum was 21 for the standalone GRU. The correction therefore provided no additional detections at this limit.

\subsection{Sensitivity of early warning performance to the threshold and predictors}

When the regional 85th percentile was used, the four-week-ahead Bayesian spline model anticipated 20 of 31 episodes and issued 52 false warnings. At the 95th percentile, it anticipated 13 of 23 episodes and issued 14 false warnings. The linear model anticipated 14 and nine episodes, with 53 and 10 false warnings, respectively. Restricting the reference period for the 90th percentile to 2022--2023 decreased the number of observations above the threshold from 584 to 455. The spline and linear models then anticipated 14 and 11 of 28 episodes and issued 17 and 16 false warnings, respectively. The spline model consistently anticipated more episodes, while the number of false warnings relative to the linear model varied with the definition used. Appendix~\ref{app:counts} presents the regional results.

The same warning rule was applied to the weekly weather models in Section~\ref{sec:weeklyweather}. The last eligible forecast date was week 35 of 2025, four weeks before the last target week. Across the 15 regions, 899 observations were eligible for warnings and 26 episodes had complete follow-up. The four-week-ahead model based on case counts and seasonality anticipated 14 episodes and issued 21 false warnings. Adding recent weather variables increased these numbers to 15 and 25, respectively. Using earlier weather observations resulted in 16 detections and 15 false warnings. Thus, the 7.45\% reduction in RMSE associated with recent weather data corresponded to one additional episode anticipated and four additional false warnings. The small number of episodes limits the interpretation of this supplementary comparison.

Across the same 26 episodes, the LSTM using 12 weekly counts anticipated 14 episodes and issued 19 false warnings. Including recent weather observations decreased detections to 13 and increased false warnings to 27, although four-week RMSE decreased by 7.47 cases. The use of earlier observations resulted in 17 detections and 17 false warnings (Table~\ref{tab:wxwarn}).

\section{Temporal variation in regional forecast performance}\label{sec:oot}

\subsection{Level and direction of reported cases at the time of forecasting}
The 2024--2025 forecasts were classified according to the latest weekly count and the direction of the change in the two-week total. Counts at or below the regional median for 2021--2023 were classified as low, those above \(H_r\) as high, and the remaining counts as intermediate. The direction was classified as increasing or decreasing if the latest two-week total increased or decreased by more than 10\% relative to the preceding two weeks. The remaining observations were classified as stable. Only data available at the forecast date were used.

\begin{table}[!htb]
\centering\small
\caption{RMSE by level and direction of reported cases at the time of forecasting, 2024--2025.}
\label{tab:phase}
\setlength{\tabcolsep}{4.2pt}
\begin{tabular}{@{}lrrrrrrrr@{}}
\toprule
&\multicolumn{4}{c}{One week ahead}&\multicolumn{4}{c}{Four weeks ahead}\\
\cmidrule(lr){2-5}\cmidrule(l){6-9}
Category&\(n\)&Linear&Spline&Reduction (\%)&\(n\)&Linear&Spline&Reduction (\%)\\
\midrule
Low & 394 & 48.76 & 65.94 & \(-35.25\) & 363 & 85.02 & 94.22 & \(-10.82\) \\
Intermediate & 910 & 79.73 & 68.89 & \(+13.60\) & 936 & 151.20 & 141.78 & \(+6.23\) \\
High & 586 & 194.95 & 172.24 & \(+11.65\) & 591 & 331.14 & 310.69 & \(+6.18\) \\
\midrule
Increasing & 557 & 149.84 & 123.75 & \(+17.41\) & 553 & 318.45 & 294.77 & \(+7.43\) \\
Stable & 646 & 101.41 & 93.22 & \(+8.08\) & 657 & 174.47 & 165.81 & \(+4.97\) \\
Decreasing & 687 & 119.71 & 116.19 & \(+2.94\) & 680 & 136.92 & 138.12 & \(-0.87\) \\
\bottomrule
\end{tabular}
\par\smallskip
\begin{minipage}{.96\linewidth}\footnotesize
Positive percentages indicate a lower RMSE for the Bayesian spline model than for the Bayesian linear model. The same 1,890 forecasts at each forecast interval were classified separately by level and direction.
\end{minipage}
\end{table}

For forecasts made four weeks in advance, the 553 observations with increasing case counts accounted for 82.4\% of the net reduction in SSE. The 252 observations with high and increasing counts accounted for 57.8\%. For increasing counts, the overall reduction in RMSE was 7.43\% (Table~\ref{tab:phase}). The corresponding reductions were 8.80\% in 2024 and 1.55\% in 2025. The 95\% range for the pooled difference in RMSE using eight-week blocks was \([-38.38,3.43]\) cases. These results provide limited evidence for selecting the model solely on the basis of the latest change in reported cases.

\clearpage
\subsection{Effect of simulated reporting delays on predictive performance}\label{sec:delay}

Reporting delays were simulated by withholding the most recent \(d=0,1,2,4\) weeks of case counts while retaining the same forecast date and target week. For a forecast made \(k\) weeks in advance, the latest available count was therefore \(k+d\) weeks before the target week. Separate models were fitted for each distinct value of \(k+d\) using observations available for the first forecast of each year. The simulation assumed that entire weeks of data were unavailable. Partial reporting and subsequent revisions were excluded.

\begin{table}[!htb]
\centering\small
\caption{Forecast errors and early warning performance of the Bayesian spline model by reporting delay.}
\label{tab:delay}
\setlength{\tabcolsep}{5pt}
\begin{tabular}{@{}rrrrrrrr@{}}
\toprule
&\multicolumn{2}{c}{RMSE (cases)}&\multicolumn{5}{c}{Four-week-ahead forecasts}\\
\cmidrule(lr){2-3}\cmidrule(l){4-8}
Delay&1 week&4 weeks&Eligible&Detected&Early&False&Already high\\
\midrule
0 & 111.31 & 204.56 & 1218 & 17 & 9 & 23 & 0 \\
1 & 151.16 & 234.27 & 1217 & 9 & 8 & 50 & 27 \\
2 & 179.18 & 263.20 & 1217 & 10 & 8 & 67 & 32 \\
4 & 234.27 & 300.79 & 1213 & 5 & 4 & 120 & 49 \\
\bottomrule
\end{tabular}
\par\smallskip
\begin{minipage}{.97\linewidth}\footnotesize
Delay is expressed in weeks. Eligibility was determined using the last available count. Of the 31 episodes, those anticipated at least two weeks in advance were classified as early detections. The last column counts false warnings issued when the actual count for that week already exceeded \(H_r\).
\end{minipage}
\end{table}

A simulated one-week reporting delay increased the RMSE of the Bayesian spline model in all 18 regions at both forecast intervals (Table~\ref{tab:delay}). For forecasts made four weeks in advance, the pooled increase was 29.71 cases. The 95\% ranges based on 20,000 paired samples were \([15.60,43.73]\) and \([13.93,44.01]\) cases for eight- and 13-week blocks, respectively. With the same delay, the RMSE of the spline model remained 11.54 cases lower than that of the linear model.

\begin{figure}[!htb]
\centering
\includegraphics[width=150mm]{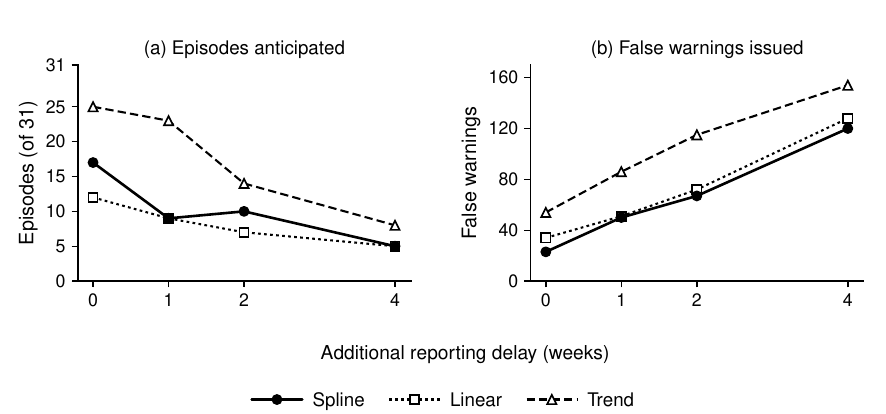}
\caption{Episodes anticipated and false warnings by reporting delay for four-week-ahead forecasts.}
\label{fig:delay}
\end{figure}

With a one-week delay, the number of episodes anticipated decreased from 17 to nine and false warnings increased from 23 to 50 (Figure~\ref{fig:delay}). All eight episodes missed after the delay had initially been anticipated one week in advance. All occurred in 2024, in Cordillera, Ilocos, Cagayan Valley, Central Luzon, CALABARZON, MIMAROPA, Western Visayas and the National Capital Region. Of the 23 episodes in 2024, 10 were anticipated without the delay and two with the delay. Seven of eight were anticipated in 2025 under both conditions. Increasing the delay to two weeks resulted in one additional detection and 17 additional false warnings.

\clearpage
\subsection{Annual differences in detection and sensitivity to delayed reports}\label{sec:compdelay}

The difference in the number of episodes anticipated by the GRU and the spline model was confined to 2024 (Table~\ref{tab:learntime}). In 2025, both models and their average anticipated seven of the eight episodes at least two weeks before onset. The average issued seven false warnings, compared with 13 for the spline model and 14 for the GRU. The corrected forecast anticipated the same seven episodes but issued 107 false warnings.

\begin{table}[!htb]
\centering\small
\caption{Four-week RMSE and early warning performance by year.}
\label{tab:learntime}
\setlength{\tabcolsep}{4.7pt}
\begin{tabular}{@{}lrrrrrrrr@{}}
\toprule
&\multicolumn{4}{c}{2024 (23 episodes)}&\multicolumn{4}{c}{2025 (8 episodes)}\\
\cmidrule(lr){2-5}\cmidrule(l){6-9}
Model & RMSE & All & Early & False & RMSE & All & Early & False\\
\midrule
Bayesian spline & 240.18 & 10 & 2 & 10 & 162.17 & 7 & 7 & 13 \\
TCN, 12 weeks & 244.71 & 12 & 7 & 29 & 156.62 & 8 & 6 & 18 \\
GRU, four weeks & 234.09 & 13 & 6 & 3 & 152.15 & 7 & 7 & 14 \\
Equal average & 234.04 & 12 & 4 & 7 & 153.26 & 7 & 7 & 7 \\
GRU correction & 266.44 & 21 & 19 & 75 & 273.83 & 7 & 7 & 107 \\
\bottomrule
\end{tabular}
\par\smallskip
\begin{minipage}{.93\linewidth}\footnotesize
Errors are classified by target year, detections by year of onset and false warnings by year of issuance. The average and correction used the GRU fitted to four weekly counts. The warning criteria are those in Table~\ref{tab:learnevents}.
\end{minipage}
\end{table}

The machine learning models were refitted with a one-week delay using the same procedure as the Bayesian models for determining the most recent available count. The GRU still had a lower four-week RMSE than the spline model (Table~\ref{tab:learnlate}). However, the number of episodes anticipated at least two weeks in advance decreased from 13 to eight for the GRU and from nine to eight for the spline model. Of the 43 false warnings issued by the GRU, 21 occurred when the count for the week of issuance already exceeded the threshold.

\begin{table}[!htb]
\centering\small
\caption{Forecast accuracy and early warning performance with a one-week reporting delay.}
\label{tab:learnlate}
\setlength{\tabcolsep}{5pt}
\begin{tabular}{@{}lrrrrrr@{}}
\toprule
&\multicolumn{2}{c}{RMSE}&\multicolumn{4}{c}{Four-week forecasts}\\
\cmidrule(lr){2-3}\cmidrule(l){4-7}
Model & 1 week & 4 weeks & All & Early & False & Already high\\
\midrule
Bayesian spline & 151.16 & 234.27 & 9 & 8 & 50 & 27 \\
TCN, 12 weeks & 149.86 & 237.09 & 15 & 8 & 75 & 28 \\
GRU, four weeks & 152.28 & 227.19 & 13 & 8 & 43 & 21 \\
Equal average & 148.69 & 226.88 & 10 & 8 & 37 & 24 \\
GRU correction & 244.97 & 284.28 & 25 & 15 & 215 & 41 \\
\bottomrule
\end{tabular}
\par\smallskip
\begin{minipage}{.93\linewidth}\footnotesize
There were 1,217 eligible region-weeks and 31 episodes. The final column counts false warnings issued when the as yet unreported count for that week exceeded the threshold.
\end{minipage}
\end{table}

\clearpage
\subsection{Estimation of corrections from earlier forecast errors}\label{sec:correction}

The standalone models could be fitted using data for 2021, while a spline forecast for that year could not be obtained from an earlier annual fit. To assess whether the shorter estimation period accounted for the larger errors of the corrected forecasts, the standalone models were refitted on the observations used for the corrections (Table~\ref{tab:short}). For the GRU, RMSE was 193.70 cases on refitting, compared with 270.20 cases when the spline forecast was used as the offset (Table~\ref{tab:controls}). The corrected forecast had a higher RMSE than both the original GRU and the spline model in all 18 regions.

\begin{table}[!htb]
\centering\small
\caption{Four-week prediction errors and warnings under alternative estimation procedures.}
\label{tab:controls}
\setlength{\tabcolsep}{4.3pt}
\begin{tabular}{@{}lrrrrrr@{}}
\toprule
Forecast & RMSE & MAE & Bias & All & Early & False\\
\midrule
Bayesian spline & 204.56 & 113.33 & \(-16.63\) & 17 & 9 & 23 \\
Standalone GRU & 197.04 & 106.73 & \(-34.88\) & 20 & 13 & 17 \\
GRU on the same observations & 193.70 & 106.38 & \(-33.90\) & 20 & 17 & 19 \\
\midrule
Equal average & 197.44 & 107.90 & \(-25.75\) & 19 & 11 & 14 \\
GRU correction & 270.20 & 155.36 & \(105.72\) & 28 & 26 & 182 \\
\midrule
Linear correction & 1343.35 & 709.89 & \(698.78\) & 31 & 31 & 668 \\
Mean of ten corrected forecasts & 239.68 & 137.62 & \(72.84\) & 25 & 21 & 119 \\
Selection by validation RMSE & 214.89 & 121.32 & \(1.94\) & 17 & 9 & 54 \\
\midrule
GRU correction excluding 2022 & 223.31 & 123.19 & \(25.19\) & 19 & 12 & 43 \\
\bottomrule
\end{tabular}
\par\smallskip
\begin{minipage}{.95\linewidth}\footnotesize
The GRU used four weeks of counts. The refitted standalone GRU used the same estimation observations and tuning options as the GRU correction. The final row excludes the 2022 forecast errors from estimation after tuning. \emph{All}, \emph{Early} and \emph{False} are defined in Table~\ref{tab:learnevents}.
\end{minipage}
\end{table}

The increase in four-week RMSE due to the GRU correction was 73.16 cases relative to the standalone GRU and 65.64 cases relative to the spline model. For eight-week blocks, the respective 95\% ranges were \([2.75,142.35]\) and \([-3.36,131.77]\) cases. For 13-week blocks, the lower limit for the comparison with the spline model increased to 1.03 cases.

\subsection{Sensitivity to the first year of spline forecasts}

Across the 924 eligible forecasts for 2022, the spline model fitted using 2021 observations predicted an average of 79.51 cases per region-week, compared with 285.33 reported cases. For the 936 forecasts for 2023, the corresponding averages were 229.52 and 229.31 cases. The spline model therefore underestimated the mean count by 205.81 cases in 2022 and overestimated it by 0.21 case in 2023.

After this difference was observed, the 2022 forecast errors were excluded from the final estimation of the corrections. The choices made during validation were retained. The mean overestimation of the GRU correction decreased from 105.72 to 25.19 cases, while false warnings decreased from 182 to 43 and detections from 28 to 19. RMSE remained higher than that of either original model. This comparison was conducted after inspection of the results and does not establish a preferred starting year for estimation.

\clearpage
\section{Evaluation using the 2026 surveillance bulletins}\label{sec:bulletins}

\subsection{Regional forecasts for January 2026}\label{sec:jan}

The specifications of the Bayesian linear and spline models, prior distributions, annual estimation procedure and warning criteria were fixed before the 2026 comparisons. The subsequent machine learning and forecast combination analyses were excluded from these comparisons. The primary measure was the RMSE of forecasts made four weeks in advance across the same 18 regions. The models for one and four weeks in advance used 4,456 and 4,349 observations through weeks 53 and 50 of 2025, respectively. Consecutive week indices accounted for week 53. No 2026 counts were used in model estimation. The archived DOH workbook was created on 15 April 2026 and the request was completed on 5 May 2026 \cite{DOH2026}. The January forecasts were therefore calculated retrospectively.

The cumulative regional counts in the DOH bulletins \cite{EB2026} had been examined during the initial data assessment. The archive contained 41 distinct bulletins through week 42. The link for week 5 referred to the week 4 bulletin. Differences between successive cumulative counts may include revisions to earlier weeks. Exact weekly counts could not be obtained from the regional graphs.

The week 1 and week 4 bulletins provided the regional totals for 4--10 and 4--31 January 2026, respectively. For the latter period, the four forecasts made in weeks 50--53 of 2025 for weeks 1--4 of 2026 were added for each region. Each forecast was made four weeks in advance on a different date. The two evaluation periods overlap.

\begin{table}[!htb]
\centering\small
\caption{Regional forecasts and corresponding DOH bulletin counts for January 2026.}
\label{tab:january}
\setlength{\tabcolsep}{5.1pt}
\begin{tabular}{@{}lrrrrrr@{}}
\toprule
&\multicolumn{2}{c}{Week 1, \(k=1\)}&\multicolumn{2}{c}{Week 1, \(k=4\)}&\multicolumn{2}{c}{Weeks 1--4, \(k=4\)}\\
\cmidrule(lr){2-3}\cmidrule(lr){4-5}\cmidrule(l){6-7}
Model&Total&RMSE&Total&RMSE&Total&RMSE\\
\midrule
Linear & 1,258 & 76.15 & 2,442 & 231.78 & 7,260 & 345.34 \\
Spline & 1,342 & 90.20 & 2,429 & 238.02 & 7,432 & 291.21 \\
Persistence & 1,107 & 61.48 & 2,963 & 337.57 & 8,234 & 210.76 \\
Trend & 650 & 32.01 & 2,039 & 258.04 & 4,437 & 537.78 \\
\bottomrule
\end{tabular}
\par\smallskip
\begin{minipage}{.95\linewidth}\footnotesize
Total denotes the sum of the 18 regional forecasts. RMSE was calculated across regions. The reported totals were 458 cases for week 1 and 9,104 cases for weeks 1--4. The latter period excludes 1--3 January.
\end{minipage}
\end{table}

Both four-week-ahead Bayesian models overestimated the week 1 count in every region. For weeks 1--4 combined, the spline model had a lower RMSE than the linear model, while persistence had the lowest RMSE (Table~\ref{tab:january}). For 4--17 January, the reported total increased from 1,680 cases in the week 2 bulletin to 6,465 in week 4 and 7,135 in week 6 \cite{EB2026}. The week 6 bulletin also reported 5,578 cases for 18--31 January. The revised total of 12,713 cases for 4--31 January was 39.6\% higher than the initial total of 9,104. Corresponding regional revisions for the two periods were unavailable. The errors based on the initial counts may therefore reflect reporting delays as well as forecast errors.

Of the 18 initial counts for week 1, four were within the 90\% predictive intervals of the Bayesian spline model for forecasts made one week in advance and five for those made four weeks in advance. Evaluation of coverage requires counts compiled after a reporting period comparable to that of the training observations.

\clearpage
\subsection{Retrospective evaluation of national two-week dengue case counts}\label{sec:national}

Of the 41 distinct bulletins, 38 provided a total of 75 national counts for two-week periods. For 36 periods, counts were available in bulletins corresponding to the second and fourth weeks after each period ended. The reported counts increased in all 36 comparisons, with a median increase of 6.24\%. The four-week updates were used as the common reference. The analysis was specified after reviewing the bulletin format and before fitting the national models. The initial and final periods reviewed for feasibility were excluded from the evaluation.

Weekly counts for 2021--2025 were summed across all 18 regions and aggregated over pairs of consecutive weeks with complete data. For a target period ending in week \(t\), the four two-week totals used as predictors ended in weeks \(t-h,t-h-2,t-h-4,t-h-6\). The national negative binomial models fitted using REML retained the seasonal terms, log offset, log count and three linear or spline terms for changes in log counts. Regional effects were excluded. Periods ending in weeks 11--37 of 2026 were evaluated when all four preceding totals were available.

The interval \(h\) was measured between the ends of the latest input period and the target period. At \(h=2\), the latest input was obtained from the bulletin for the second week after the target period ended. At \(h=4\), it was obtained from the bulletin for the final week of the target period. Neither comparison provided advance warning.

\begin{table}[!htb]
\centering\small
\caption{Errors in estimated national two-week totals by interval between period endings, 2026.}
\label{tab:national}
\setlength{\tabcolsep}{5.1pt}
\begin{tabular}{@{}rrrrrrrr@{}}
\toprule
&&\multicolumn{3}{c}{RMSE (cases)}&\multicolumn{2}{c}{MAE (cases)}&\\
\cmidrule(lr){3-5}\cmidrule(lr){6-7}
\(h\)&\(n\)&Linear&Spline&Persistence&Linear&Spline&Lower spline error\\
\midrule
2 & 27 & 934.5 & 939.8 & 1,915.5 & 693.6 & 658.3 & 17 \\
4 & 26 & 1,957.2 & 2,279.6 & 3,734.5 & 1,563.5 & 1,693.0 & 14 \\
6 & 24 & 3,080.5 & 3,782.7 & 5,451.2 & 2,510.3 & 2,877.4 & 11 \\
8 & 22 & 4,017.4 & 4,448.5 & 7,106.2 & 3,388.1 & 3,355.9 & 12 \\
\bottomrule
\end{tabular}
\par\smallskip
\begin{minipage}{.95\linewidth}\footnotesize
The last column gives the number of periods with a smaller absolute error for the spline model. All models in each row were evaluated for the same periods. Successive periods overlap by one week.
\end{minipage}
\end{table}

\begin{figure}[!htb]
\centering
\includegraphics[width=150mm]{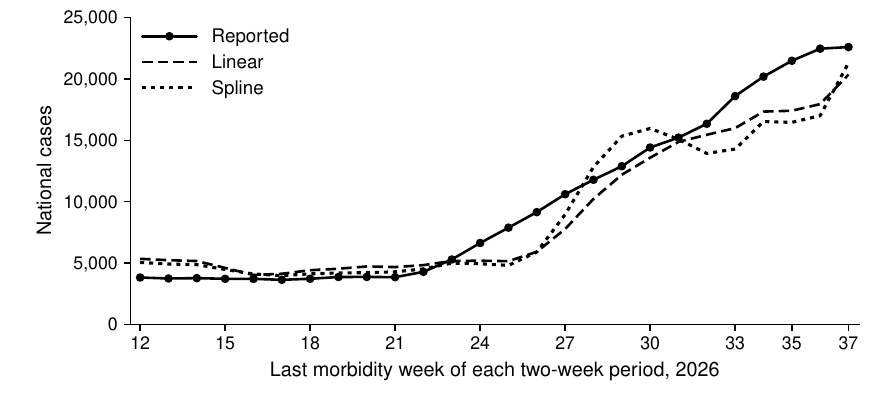}
\caption{Reported and estimated national two-week dengue case counts at \(h=4\).}
\label{fig:national}
\end{figure}

At \(h=4\), the spline model had a smaller absolute error in 14 of 26 periods but a 16.47\% higher RMSE than the linear model (Table~\ref{tab:national}). The increases were 16.64\% and 16.30\% for nonoverlapping periods ending in even- and odd-numbered weeks, respectively. Both models underestimated the increase in reported cases during weeks 32--36 (Figure~\ref{fig:national}).

\clearpage

\section{Discussion}\label{sec:discussion}

\subsection{Regional differences in forecast accuracy and timing of peak case counts}

Olana et al.~\cite{Olana2026} identified geographic clusters of dengue cases in the Philippines. Regional differences in forecast accuracy cannot be interpreted as differences in the risk of infection. Central Luzon, CALABARZON and Central Visayas accounted for more than half of the net reduction in squared error. The Bayesian spline model retained a lower RMSE at both intervals after these regions were excluded.

Since forecast errors are squared when calculating RMSE, reducing a few large errors during weeks of high counts can considerably decrease the pooled RMSE (Table~\ref{tab:origin}). In Central Visayas, the Bayesian spline model had a lower four-week-ahead RMSE in both years. However, neither Bayesian model anticipated the onset of the only episode identified in the region.

For each region and year, the highest count predicted four weeks in advance was compared with the highest observed count. Ties were resolved by retaining the earliest week. The use of splines reduced the mean absolute error in the estimated maximum from 218.18 to 172.56 cases. However, the median absolute error in peak timing remained at four weeks. In 30 of 36 comparisons, the predicted peak occurred after the observed peak. Each maximum was identified retrospectively from the weekly forecasts.

With a simulated one-week reporting delay, 27 of the 50 false warnings issued by the spline model occurred when the count for the week of issuance already exceeded the threshold. That count was unavailable to the model. A warning in these instances may reflect an episode already in progress.

\subsection{Sensitivity of model comparisons to individual observations}

When the latest count was at or below the regional median, the use of splines increased RMSE by 35.25\% at one week and 10.82\% at four weeks (Table~\ref{tab:phase}). In the NCR, the count decreased from 822 in week 44 of 2025 to 174 in week 45, while the number of localities with positive counts decreased from 17 to 15. Using the same four observations, the spline model predicted 1,003 and 790 cases for weeks 46 and 49, compared with 140 and 153 reported cases, respectively. The data could not distinguish changes in reporting from changes in disease occurrence. Excluding the two observations with the largest excess squared errors at each forecast interval reversed the comparison among low counts. All observations were retained in the primary analysis.

For the national two-week totals at \(h=4\), the linear model retained a lower RMSE when any single period was excluded. The spline model had a lower RMSE in two of 21 comparisons excluding six consecutive periods. Using 20,000 paired samples of four consecutive ending weeks, the central 95\% range for the difference in RMSE was \([-132,697]\) cases. The national and regional analyses differed in geographic coverage, reporting interval and estimation method. The difference in performance cannot be attributed to the change in year alone.

\subsection{Interpretation of weekly and monthly changes in reported cases}

In the Cordillera Administrative Region, the decrease in cases during the last two weeks ending in August 2024 preceded a decrease in the September total. Including the change between consecutive two-week totals reduced monthly RMSE even when modeled linearly. The 28-day total alone did not improve the forecast. The comparison measures the contribution of weekly information to the same monthly forecast. The reduction in RMSE associated with the weekly change decreased from 5.83\% to 1.03\% when the weekly data ended seven days earlier. The bootstrap range for the direct comparison included zero.

\clearpage
Weekly and monthly changes differed in direction in 111 of 431 comparisons. For these 111 observations, including \(Z\) decreased the number of correct predictions of the direction of the subsequent monthly change from 73 to 70. Across all 431 observations, the number increased from 277 to 291. A forecast closer to the reported total may still indicate an incorrect direction of change.

When the mean daily count for the month decreased and the two-week total increased, including \(Z\) reduced RMSE by 5.82\% in 2024 but increased it by 18.43\% in 2025, for an overall increase of 4.74\%. When the mean daily count for the month increased and the two-week total decreased, RMSE decreased by 7.55\% and 4.16\%, respectively. The improvement was more consistent when the weekly counts indicated a decrease.

\subsection{Seasonality and the predictive contribution of weather variables}

Including recent air temperature, specific humidity and rainfall reduced four-week-ahead RMSE from 197.14 to 182.46 cases after accounting for annual variation. With semiannual variation also included, RMSE decreased from 188.75 to 184.12 cases. Deviations from seasonal means alone increased RMSE. The weather variables and seasonal terms may account for some of the same variation in reported cases.

To assess the influence of the nearest MERRA-2 grid center used for the NCR, the models were refitted for the other 14 regions. Across 1,274 forecasts, recent weather data reduced RMSE by 6.46\% with annual variation alone and by 1.89\% with annual and semiannual variation, compared with 7.45\% and 2.46\% for all 15 regions. Using earlier weather observations with both harmonics in the 15 regions reduced RMSE from 188.75 to 179.44 cases. The 95\% range for the difference based on 20,000 paired samples of eight-week blocks was \([-25.33,4.43]\) cases.

In supplementary comparisons, excluding rainfall resulted in the largest increase in one-week-ahead RMSE (2.52 cases). The 95\% ranges were \([0.07,4.88]\) and \([-0.08,4.78]\) cases for eight- and 13-week blocks, respectively. For forecasts made four weeks in advance, excluding air temperature resulted in the largest increase (3.64 cases), with an eight-week block range of \([-4.07,11.42]\). These comparisons measure the contribution of each variable conditional on the other predictors. They do not establish a causal relationship or the time between exposure and infection.

Cruz et al.~\cite{Cruz2024} reported associations with minimum temperature and diurnal temperature range at Philippine study sites. The regional daily means used in the present study do not capture these within-day differences. Specific humidity also differs from the relative humidity considered by Xu et al.~\cite{Xu2020}. Further analysis could include daily minimum and maximum temperatures and rainfall for the same geographic areas, with the date of availability recorded for each variable.

\subsection{Averaging and correction of regional forecasts}

Although the GRU and spline model anticipated different episodes in 2024, their forecast errors usually had the same sign. For forecasts made four weeks in advance, the reported count was between the two forecasts, including either endpoint, in only 12.4\% of observations. Whenever both forecasts were above or both were below the observed count, their average could be no closer to the count than the more accurate forecast. The decrease in false warnings was accompanied by a decrease in the number of episodes anticipated at least two weeks in advance from 13 for the GRU to 11 for the average.

The distinction between the two methods of combining forecasts is particularly relevant to the 2022 observations. A correction estimated when the spline model substantially underestimated counts may increase subsequent forecasts even when the original model is already overestimating them. In 2025 the mean overestimation increased from 21.42 cases for the spline model to 130.73 cases for the GRU correction. The reduction in bias after excluding 2022 is consistent with sensitivity to the period of estimation. Omitting the 2022 observations also reduced the estimation sample, which limits the attribution of this difference to the errors for that year alone.

The use of an LSTM to predict residuals in Quezon City \cite{Eligado2026} involved an additive adjustment to components of a decomposed series. The adjustment in equation~\eqref{eq:ml} was multiplicative and was estimated from earlier regional forecasts. The findings for the latter procedure cannot be extended to all combinations of regression and neural network models. Similarly, the relative performance of recurrent and tree-based forecasts may depend on whether a separate model is fitted for each forecast interval and whether the outcome is a count or a morbidity rate \cite{Silva2026}.

\subsection{Implications for the evaluation of early warning models}

For forecasts made four weeks in advance, RMSE was 296.71 cases for the trend model and 204.56 cases for the Bayesian spline model. However, the trend model anticipated 21 episodes at least two weeks in advance, compared with nine for the spline model. Limiting false warnings to one, two and four per 100 eligible weeks yielded a maximum of 17, 19 and 24 episodes anticipated by the trend model and 13, 17 and 20 by the spline model, respectively. The trend model consequently provides a useful reference for the evaluation of early warning performance.

The five episodes anticipated by the GRU and missed by the spline model occurred within five consecutive weeks in 2024. They were also anticipated by the TCN using 12 weeks of counts and by the trend model. Their concentration in time limits the extent to which the additional detections can be regarded as independent evidence of a difference between models. In particular, a similar increase across regions may reflect common seasonal conditions or reporting patterns. The weekly counts alone cannot distinguish these explanations.

The acceptable frequency of false warnings depends on the intended response. A review of staffing requirements may accommodate more false warnings than a resource-intensive intervention. Consistent with the operational guidance of the World Health Organization \cite{WHO2020} and the evaluation of dengue forecasts in Vietnam \cite{Campbell2026}, a prospective evaluation should specify the intended response, required lead time and local definition of an episode. Missed episodes and repeated warnings should be reported separately.

\subsection{Scope and limitations of the study}

Both evaluation years informed the selection of the spline terms and the subsequent examination of the GRU. Neither year was independent of model development. Resampling consecutive weeks retained the contemporaneous association among regions but could not account for model selection, seasonal changes in the distribution of errors or the limited number of years. The reported ranges were calculated separately for each comparison. They do not provide simultaneous coverage across the ten specifications. The 31 episodes limit region-specific comparisons. A constant regional threshold may classify a seasonal peak as an episode and exclude an unusual increase from a low initial count \cite{Brady2015}.

The analysis used archived counts and approximate week endings. Reporting delays and revisions may affect the predictors and the dates on which thresholds are exceeded \cite{Beesley2022,Koemen2026}. The simulation withheld entire weeks. File creation dates alone cannot establish which counts were available on a given forecast date.

The regression models assumed common effects of weekly changes across regions. The machine learning models allowed the contribution of these changes to depend on the regional indicators. Analyses of smaller geographic units would require explicit treatment of zeros, incomplete reporting and boundary changes. Population data would permit comparisons of incidence rates. Testing volumes, positivity rates by assay and hospital admissions would help distinguish changes in reported cases associated with testing frequency from those accompanied by an increase in clinical demand.

\clearpage
\section{Conclusion}

For the 2024--2025 regional forecasts, modeling the three most recent weekly changes in log case counts using cubic regression splines reduced RMSE at both forecast intervals relative to the linear specification. Most of the reduction in squared error occurred after the regional threshold had already been exceeded. Including the change between consecutive two-week totals reduced RMSE for the following month by 5.83\%. The reduction in four-week RMSE associated with the inclusion of weather variables in the weekly spline model decreased from 7.45\% to 2.46\% after accounting for semiannual variation.

For forecasts made four weeks in advance, all ten averages reduced RMSE relative to the Bayesian spline model. Nine also reduced RMSE relative to the corresponding machine learning model. None of the ten estimated corrections reduced RMSE relative to the spline model. The GRU using four weeks of counts anticipated 20 of 31 episodes and issued 17 false warnings, compared with 17 episodes and 23 false warnings for the spline model. The five episodes anticipated by the GRU and missed by the spline model occurred in weeks 24--28 of 2024. Averaging the GRU and spline forecasts yielded 19 detections and 14 false warnings. The GRU correction anticipated 28 episodes but issued 182 false warnings. When the most recent count was withheld, the standalone GRU and the spline model each anticipated eight episodes at least two weeks before onset. Lower forecast errors did not consistently translate into earlier warnings or fewer false warnings. Both evaluation years informed model selection. Independent evaluation requires dated regional reports identifying the weekly counts available on each forecast date. The 2026 bulletins did not provide this information.

\section*{Data and code availability}

The weekly counts were obtained from the \texttt{MBD\_Dengue} worksheet of the DOH workbook \cite{DOH2026}. The monthly counts were obtained through two DOH Freedom of Information requests \cite{DOHmA,DOHmB}. The 2026 comparisons used DOH surveillance bulletins \cite{EB2026}. Weather data were obtained from NASA \cite{MERRA,IMERG,MODIS}. The accompanying \LaTeX{} archive contains the manuscript, references, tables and figures. The regional series, R and Python scripts, forecasts and diagnostic records are retained in the author's private study archive.

\section*{Use of generative AI}

OpenAI's Codex were used to assist with the literature search, verification and debugging of python codes used in the statistical analysis, and a grammar and coherence check on the manusript prior to submission.

\clearpage
\appendix
\section{Model specification and numerical verification}\label{app:search}
\begingroup\small

\subsection{Selection of spline terms}

Table~\ref{tab:terms} identifies the predictors modeled using splines in each REML specification. The remaining predictors were included as linear terms. For forecasts made four weeks in advance, RMSE was 226.12 cases when a spline was fitted only to the latest log count, 204.61 cases when splines were fitted only to the three weekly changes, and 214.45 cases when splines were fitted to all four predictors. Increasing the number of knots for each change from five to nine further reduced RMSE by 0.72 and 0.34 cases at one and four weeks, respectively. Five knots were retained for comparability across estimation methods. The optimal number of knots was not established.

\begin{table}[!htb]
\centering\small
\caption{Forecast errors by spline specification for the 2024--2025 observations using REML.}
\label{tab:terms}
\setlength{\tabcolsep}{7pt}
\begin{tabular}{@{}lcrrrr@{}}
\toprule
& & \multicolumn{2}{c}{One week ahead}& \multicolumn{2}{c}{Four weeks ahead}\\
\cmidrule(lr){3-4}\cmidrule(l){5-6}
Spline terms & Knots per term & RMSE & MAE & RMSE & MAE\\
\midrule
% Generated by python/make_tables.py
None & --- & $123.87$ & $64.56$ & $216.96$ & $120.25$ \\
Log count & 5 & $121.12$ & $63.97$ & $226.12$ & $122.71$ \\
Latest weekly change & 5 & $114.78$ & $59.22$ & $207.60$ & $115.06$ \\
Two earlier changes & 5 & $117.69$ & $61.85$ & $213.13$ & $118.02$ \\
Three changes & 5 & $111.22$ & $57.36$ & $204.61$ & $113.27$ \\
Log count and three changes & 5 & $111.22$ & $57.36$ & $214.45$ & $115.10$ \\
Three changes & 9 & $110.50$ & $56.82$ & $204.28$ & $112.96$ \\
Log count and three changes & 9 & $110.50$ & $56.82$ & $213.10$ & $114.49$ \\
\bottomrule
\end{tabular}
\end{table}

\subsection{Spline basis and prior distributions}\label{app:fit}

For \(n_{\rm tr}\) training observations, standard deviations for the REML and Bayesian models were computed using divisors \(n_{\rm tr}-1\) and \(n_{\rm tr}\), respectively. Both methods used the same knots on the original scale. The penalty in \texttt{mgcv} was the integrated squared second derivative. For the centered training basis \(A\), let \(U_+\) and \(\Lambda_+\) denote the eigenvectors and positive eigenvalues of the penalty matrix. The columns of \(B=AU_+\Lambda_+^{-1/2}\) were regressed on an intercept and the corresponding standardized log change. The residual matrix was divided by its root mean squared row norm. The same projection coefficients and scaling were applied to the forecast observations. Including the linear component preserved the centered spline space up to a constant. For the 12 transformations, the maximum absolute residual from comparing the spaces in both directions was below \(10^{-10}\).

Independent \(N(0,0.35^2)\) priors were assigned to the seven common coefficients, including the three linear change terms. For component \(j\) of the regional effects, \(b_{rj}=\sigma_j(a_{rj}-\bar a_j)\), where the \(a_{rj}\) are independent standard normal variables, \(\bar a_j\) is their regional mean and \(\sigma_j\) has a half-normal prior with scale 0.20. The nonlinear coefficients were conditionally independent given their scales, with \(\gamma_j\mid\tau_j\sim N_3(0,\tau_j^2 I_3)\) and independent \(\log\tau_j\sim N(\log 0.05,0.8^2)\). The prior for dispersion was \(\log\phi\sim N(\log 6,1)\). Separate penalties were estimated using REML for each spline and each of the three regional components.

\subsection{Estimation and convergence diagnostics}

All REML models converged using \texttt{mgcv} 1.9-3 in R 4.5.2. Four chains were used for NumPyro's No-U-Turn sampler \cite{Hoffman2014} with target acceptance 0.90. Each chain used 800 warm-up and 1,600 retained iterations for the linear models and 900 and 1,800, respectively, for the spline models. The eight original fits had rank-normalized and folded split \(\widehat R<1.006\), with bulk and tail effective sample sizes above 1,138 and 718 \cite{Vehtari2021}. The forecast histories were reconstructed, 18,900 weekly predictions were checked and 880 sampled quantile boundaries were verified.

The 2026 four-week-ahead Bayesian linear model initially exceeded the \(\widehat R\) limit of 1.01 and was refitted using a target acceptance of 0.95, 1,500 warm-up and 3,400 retained iterations per chain. All 24 fits for the additional reporting delays and 2026 regional comparisons had final \(\widehat R<1.007\) and bulk and tail effective sample sizes above 691 and 1,335, respectively. No divergences or tree-depth warnings were recorded for the retained fits.

\clearpage
\endgroup
\section{Regional thresholds and early warning performance}\label{app:counts}

Table~\ref{tab:episodes} presents the regional results summarized in Table~\ref{tab:warning}. Each \(H_r\) was calculated using 156 weekly observations, except for Bicol and Caraga, which had 155 observations each. The column labeled \emph{High} gives the number of weeks in which the observed count exceeded \(H_r\) out of 105 weeks. The column labeled \emph{Eligible} gives the number of weeks eligible for a warning out of 100 weeks with complete follow-up.

\begin{table}[!htb]
\centering\small
\caption{Regional thresholds, episodes anticipated and false warnings for four-week-ahead forecasts.}
\label{tab:episodes}
\setlength{\tabcolsep}{3.45pt}
\renewcommand{\arraystretch}{1.23}
\begin{tabular}{@{}lrrrrrrrrrr@{}}
\toprule
&&\multicolumn{2}{c}{Weeks}&&\multicolumn{3}{c}{Detected}&\multicolumn{3}{c}{False}\\
\cmidrule(lr){3-4}\cmidrule(lr){6-8}\cmidrule(l){9-11}
Region & \(H_r\)& High & Eligible & Onsets & L & S & T & L & S & T\\
\midrule
Ilocos & 343.5 & 32 & 68 & 2 & 1 & 2 & 2 & 0 & 0 & 1 \\
Cagayan Valley & 487.5 & 19 & 81 & 1 & 1 & 1 & 1 & 3 & 3 & 4 \\
Central Luzon & 1,219.5 & 46 & 56 & 4 & 1 & 2 & 2 & 0 & 0 & 0 \\
CALABARZON & 726.5 & 55 & 45 & 2 & 2 & 2 & 2 & 0 & 0 & 0 \\
MIMAROPA & 416.0 & 18 & 82 & 1 & 0 & 1 & 1 & 2 & 2 & 6 \\
Bicol & 54.0 & 28 & 72 & 3 & 1 & 1 & 3 & 1 & 0 & 1 \\
Western Visayas & 241.0 & 60 & 40 & 2 & 1 & 2 & 2 & 5 & 3 & 1 \\
Central Visayas & 369.0 & 32 & 68 & 1 & 0 & 0 & 1 & 6 & 1 & 2 \\
Eastern Visayas & 178.0 & 11 & 89 & 1 & 0 & 0 & 1 & 0 & 0 & 5 \\
Zamboanga Peninsula & 361.5 & 13 & 87 & 1 & 0 & 0 & 1 & 0 & 0 & 1 \\
Northern Mindanao & 415.0 & 23 & 77 & 1 & 0 & 0 & 1 & 1 & 0 & 5 \\
Davao & 467.5 & 28 & 72 & 4 & 0 & 0 & 1 & 1 & 3 & 6 \\
SOCCSKSARGEN & 351.0 & 39 & 61 & 1 & 1 & 1 & 1 & 5 & 3 & 8 \\
Caraga & 166.0 & 53 & 47 & 1 & 0 & 0 & 1 & 0 & 0 & 1 \\
Cordillera & 477.0 & 20 & 80 & 1 & 0 & 1 & 0 & 0 & 0 & 1 \\
National Capital & 827.0 & 45 & 55 & 2 & 2 & 2 & 2 & 0 & 0 & 0 \\
BARMM & 194.5 & 24 & 76 & 1 & 1 & 1 & 1 & 9 & 7 & 12 \\
Negros Island & 244.0 & 38 & 62 & 2 & 1 & 1 & 2 & 1 & 1 & 0 \\
\midrule
Total & --- & 584 & 1,218 & 31 & 12 & 17 & 25 & 34 & 23 & 54 \\
\bottomrule
\end{tabular}
\par\smallskip
\begin{minipage}{.95\linewidth}\footnotesize
L and S denote the Bayesian linear and spline models, respectively, and T denotes the trend model. Onsets refer to episodes with a complete observation period. Detected refers to distinct episodes anticipated, while False refers to warnings followed by no onset within four weeks.
\end{minipage}
\end{table}

The Bayesian spline model anticipated one additional episode in each of Ilocos, Central Luzon, \mbox{MIMAROPA}, Western Visayas and Cordillera relative to the Bayesian linear model. The regional distribution of false warnings differed from that of the additional detections. In Central Visayas, the number of false warnings decreased from six to one, although neither Bayesian model anticipated the only qualifying episode. In Davao, the spline model issued two more false warnings than the linear model, and both models missed all four episodes. Since only one to four episodes met the study criteria in each region, regional percentages would be sensitive to the classification of a single episode.

Western Visayas recorded 60 weeks with counts above the regional threshold but only two distinct episodes. Under the definition used in this study, another episode can begin only after at least two consecutive weeks with counts at or below the threshold.

\clearpage
\section{Weekly dengue forecasts by region}\label{app:regions}
\begin{figure}[!ht]
\centering
\includegraphics[width=150mm]{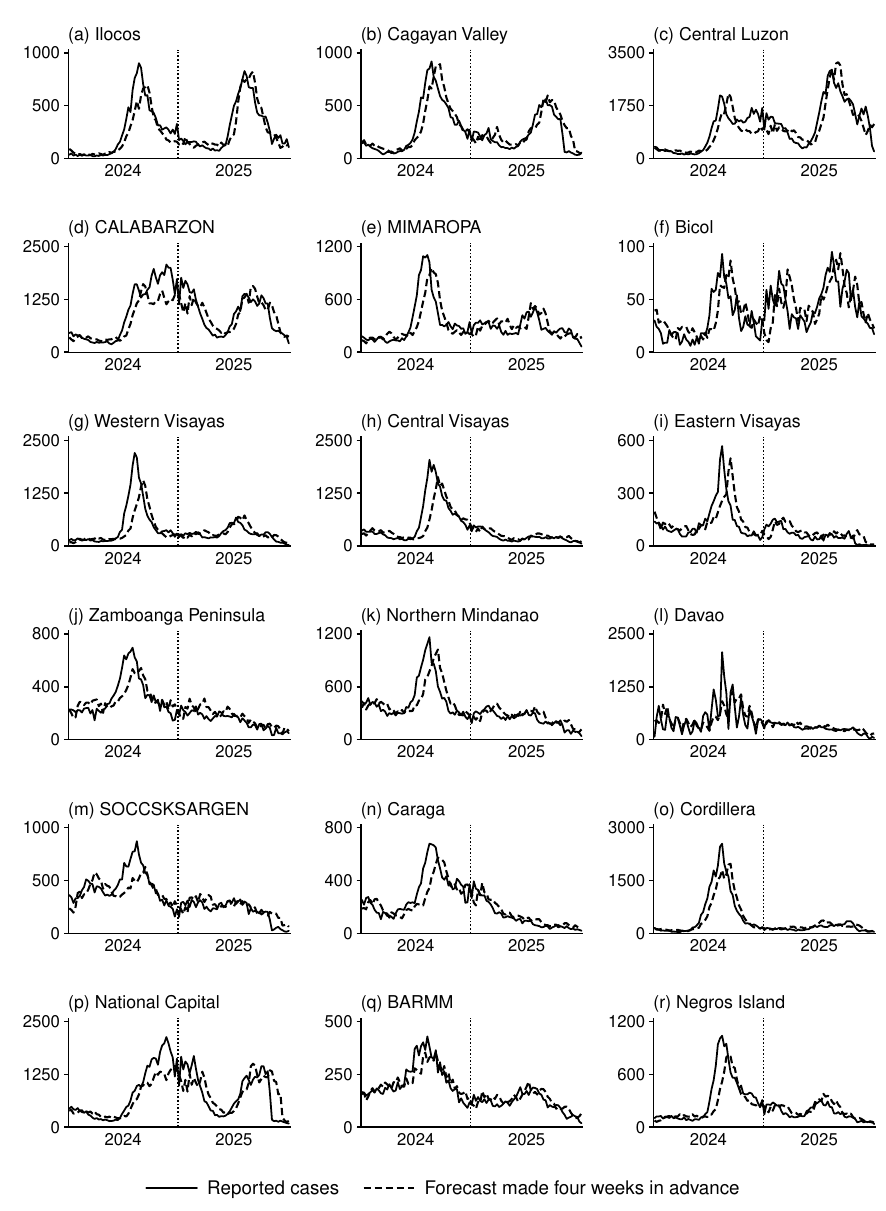}
\caption{Reported cases and Bayesian spline forecasts made four weeks in advance. Vertical scales vary by region.}
\label{fig:series}
\end{figure}

\clearpage
\section{Estimation and validation of the machine learning models}\label{app:learning}

\subsection{Representation of the predictors}

Log counts and first differences were standardized separately using the mean and standard deviation over the training sequences. For the neural networks, the two series were ordered from the earliest to the most recent week. A zero was placed in the first position of the standardized differences. The regional indicators, seasonal terms and standardized latest log count were combined with the output of the network. Weather variables were included at this stage only for the supplementary comparison across 15 regions.

The MLP used a single hidden layer with eight units and a hyperbolic tangent activation for the concatenated sequence. The GRU and LSTM each used the final hidden state of a single recurrent layer with eight units. The TCN used three causal convolutional layers with eight channels each, a filter width of three, dilations of one, two and four, and rectified linear activations. Only observations preceding or coinciding with each position were used. The final position was retained. For all four networks, the combined predictors were passed through a layer of eight units with a hyperbolic tangent activation and a linear output added to the offset.

The neural networks were fitted using full batches and the AdamW algorithm \cite{Loshchilov2019} with a learning rate of 0.012, a weight decay coefficient of 0.01 and a maximum gradient norm of two. The final layer was initialized with a zero intercept and normally distributed weights with mean zero and standard deviation 0.025. The boosted trees used a learning rate of 0.055, a minimum child weight of 55, a quadratic penalty of 20 and a maximum step size of 0.5. The first and second derivatives of equation~\eqref{eq:nbtraining} were used in fitting the trees.

\subsection{Chronological validation and initialization}

Let \(t_0\) denote the first target week of the evaluation year, \(d\) the reporting delay and \(c=t_0-k-d\). Validation periods consisted of weeks \(c-51,\ldots,c-26\) and \(c-25,\ldots,c\). For each period starting in week \(v\), estimation was restricted to outcomes through week \(v-k-d\). The final model was fitted using outcomes through \(c\). Previously generated spline forecasts for the correction retained their own annual estimation dates.

The models were evaluated after 10, 20, 40, 60, 90 and 120 training epochs or boosting rounds. The corrections and the standalone models refitted on the same observations were also evaluated after five epochs or rounds. Tree depths of two and three were compared. The choice minimized pooled validation RMSE. The same warning rule was applied after estimation. Forecasts on the count scale were averaged over two neural initializations for validation and five for the final forecasts. The five seeds were 41, 43, 47, 53 and 59. For the GRU using four weekly counts, the RMSEs of forecasts made four weeks in advance ranged from 192.86 to 210.75 cases for the standalone model and from 247.58 to 290.43 cases for the correction.

\clearpage
\subsection{Standalone models fitted on the observations used for correction}

The four-week-ahead results for the standalone models refitted using the shorter estimation periods are given in Table~\ref{tab:short}. The inclusion of five training epochs or boosting rounds as an additional option distinguishes these fits from the original standalone models. Differences between the two sets of standalone forecasts cannot be attributed solely to the amount of training data.

\begin{table}[!htb]
\centering\small
\caption{Standalone models refitted on the correction samples and bias of the corrected forecasts.}
\label{tab:short}
\setlength{\tabcolsep}{5.6pt}
\begin{tabular}{@{}lrrrrrrr@{}}
\toprule
&&\multicolumn{2}{c}{Standalone RMSE}&\multicolumn{3}{c}{Standalone warnings}&Corrected\\
\cmidrule(lr){3-4}\cmidrule(lr){5-7}
Model & Weeks & 1 week & 4 weeks & All & Early & False & Bias\\
\midrule
XGBoost & 4 & 114.53 & 217.38 & 11 & 9 & 37 & 28.84 \\
 & 12 & 111.09 & 217.29 & 9 & 5 & 37 & 28.90 \\
\midrule
MLP & 4 & 114.20 & 210.08 & 18 & 12 & 37 & 85.67 \\
 & 12 & 112.54 & 210.30 & 16 & 7 & 45 & 77.03 \\
\midrule
GRU & 4 & 118.89 & 193.70 & 20 & 17 & 19 & 105.72 \\
 & 12 & 117.95 & 209.10 & 17 & 12 & 38 & 110.91 \\
\midrule
LSTM & 4 & 118.30 & 204.30 & 20 & 12 & 20 & 75.64 \\
 & 12 & 117.62 & 201.80 & 19 & 12 & 22 & 78.48 \\
\midrule
TCN & 4 & 116.85 & 204.64 & 20 & 15 & 21 & 66.71 \\
 & 12 & 114.06 & 214.93 & 19 & 11 & 49 & 70.52 \\
\bottomrule
\end{tabular}
\par\smallskip
\begin{minipage}{.94\linewidth}\footnotesize
Warning counts and the bias of the corrected forecast refer to predictions made four weeks in advance. Positive bias indicates overestimation. \emph{Weeks} denotes the number of previous weekly counts.
\end{minipage}
\end{table}

A separate linear correction was fitted to the standardized latest log count, three log changes, seasonal terms and regional indicators. A quadratic penalty \(\lambda\lVert\theta\rVert^2/2\) was added to the mean loss, excluding the intercept from \(\theta\). The values of \(\lambda\) considered were 0.001, 0.01, 0.1 and 1. The corrected forecasts were also averaged across the ten machine learning specifications. For a separate comparison, the unadjusted spline model and the ten corrections were ranked by validation RMSE before each evaluation year. For forecasts made four weeks in advance, the spline model was selected for 2024 and the XGBoost correction using four weeks of counts for 2025. The GRU correction using four weeks of counts ranked ninth in both years.

\subsection{Earlier forecasts used to estimate the corrections}

Eight additional Bayesian spline models were fitted for 2022 and 2023 using effective intervals of one, two, four and five weeks. Four chains were used for each model. Three initial fits failed the diagnostic criteria and were repeated with higher target acceptance probabilities. The final one-week fit for 2022 used an equivalent noncentered parameterization for the spline coefficients. Across the eight retained fits, \(\widehat R<1.004\), bulk and tail effective sample sizes exceeded 1,100 and no divergences or tree-depth warnings were recorded.

\clearpage
\subsection{Additional comparisons of early warning performance}

For forecasts made one week in advance, the standalone GRU using four weeks of counts anticipated seven episodes and issued six false warnings. The corrected forecast anticipated 13 episodes and issued 29 false warnings (Table~\ref{tab:onewarn}). The forecasts refer to the following week, while the verification period for warnings remained four weeks.

\begin{table}[!htb]
\centering\small
\caption{Episode detection and false warnings for forecasts made one week in advance.}
\label{tab:onewarn}
\setlength{\tabcolsep}{5.6pt}
\begin{tabular}{@{}lrrrrrrrrrr@{}}
\toprule
&&\multicolumn{3}{c}{Standalone}&\multicolumn{3}{c}{Equal average}&\multicolumn{3}{c}{Correction}\\
\cmidrule(lr){3-5}\cmidrule(lr){6-8}\cmidrule(l){9-11}
Model & Weeks & All & Early & False & All & Early & False & All & Early & False\\
\midrule
XGBoost & 4 & 9 & 1 & 7 & 7 & 1 & 7 & 10 & 3 & 22 \\
 & 12 & 9 & 3 & 9 & 8 & 2 & 8 & 11 & 4 & 22 \\
\midrule
MLP & 4 & 8 & 2 & 8 & 8 & 2 & 10 & 16 & 7 & 51 \\
 & 12 & 7 & 2 & 11 & 8 & 2 & 10 & 15 & 5 & 39 \\
\midrule
GRU & 4 & 7 & 2 & 6 & 8 & 2 & 7 & 13 & 5 & 29 \\
 & 12 & 7 & 2 & 4 & 8 & 2 & 8 & 12 & 5 & 27 \\
\midrule
LSTM & 4 & 13 & 2 & 8 & 9 & 1 & 9 & 14 & 6 & 39 \\
 & 12 & 8 & 1 & 4 & 6 & 1 & 7 & 14 & 5 & 38 \\
\midrule
TCN & 4 & 6 & 0 & 5 & 4 & 0 & 7 & 15 & 5 & 45 \\
 & 12 & 8 & 0 & 9 & 6 & 0 & 11 & 14 & 6 & 38 \\
\bottomrule
\end{tabular}
\par\smallskip
\begin{minipage}{.94\linewidth}\footnotesize
\emph{Weeks} denotes the number of previous weekly counts. The 31 episodes and 1,218 eligible region-weeks are the same as those in Table~\ref{tab:learnevents}.
\end{minipage}
\end{table}

For the weather comparison, 26 episodes had complete follow-up across 15 regions. The MLP anticipated 17 episodes under each specification (Table~\ref{tab:wxwarn}). Including the earlier weather observations decreased the number of false warnings from 31 to 15 relative to the model without weather variables.

\begin{table}[!htb]
\centering\small
\caption{Four-week forecasts and warnings by period of weather observation across 15 regions.}
\label{tab:wxwarn}
\setlength{\tabcolsep}{6.3pt}
\begin{tabular}{@{}lrrrrrrrrr@{}}
\toprule
&\multicolumn{3}{c}{No weather}&\multicolumn{3}{c}{Recent}&\multicolumn{3}{c}{Earlier}\\
\cmidrule(lr){2-4}\cmidrule(lr){5-7}\cmidrule(l){8-10}
Model & All & Early & False & All & Early & False & All & Early & False\\
\midrule
REML spline & 14 & 6 & 21 & 15 & 8 & 25 & 16 & 8 & 15 \\
\midrule
XGBoost & 12 & 7 & 28 & 16 & 8 & 30 & 10 & 6 & 13 \\
MLP & 17 & 7 & 31 & 17 & 8 & 29 & 17 & 10 & 15 \\
GRU & 14 & 6 & 16 & 14 & 8 & 27 & 15 & 9 & 24 \\
LSTM & 14 & 9 & 19 & 13 & 8 & 27 & 17 & 10 & 17 \\
TCN & 15 & 11 & 33 & 14 & 9 & 29 & 17 & 11 & 14 \\
\bottomrule
\end{tabular}
\par\smallskip
\begin{minipage}{.94\linewidth}\footnotesize
Each comparison covered 26 episodes and 899 eligible region-weeks. \emph{Early} denotes episodes anticipated at least two weeks before onset. The machine learning models used 12 weeks of counts. The weather periods are defined in Table~\ref{tab:wxlearn}.
\end{minipage}
\end{table}

\clearpage
\section{Warning lead time by region and week of onset}\label{app:timing}
\begin{figure}[!htb]
\centering
\includegraphics[width=156mm]{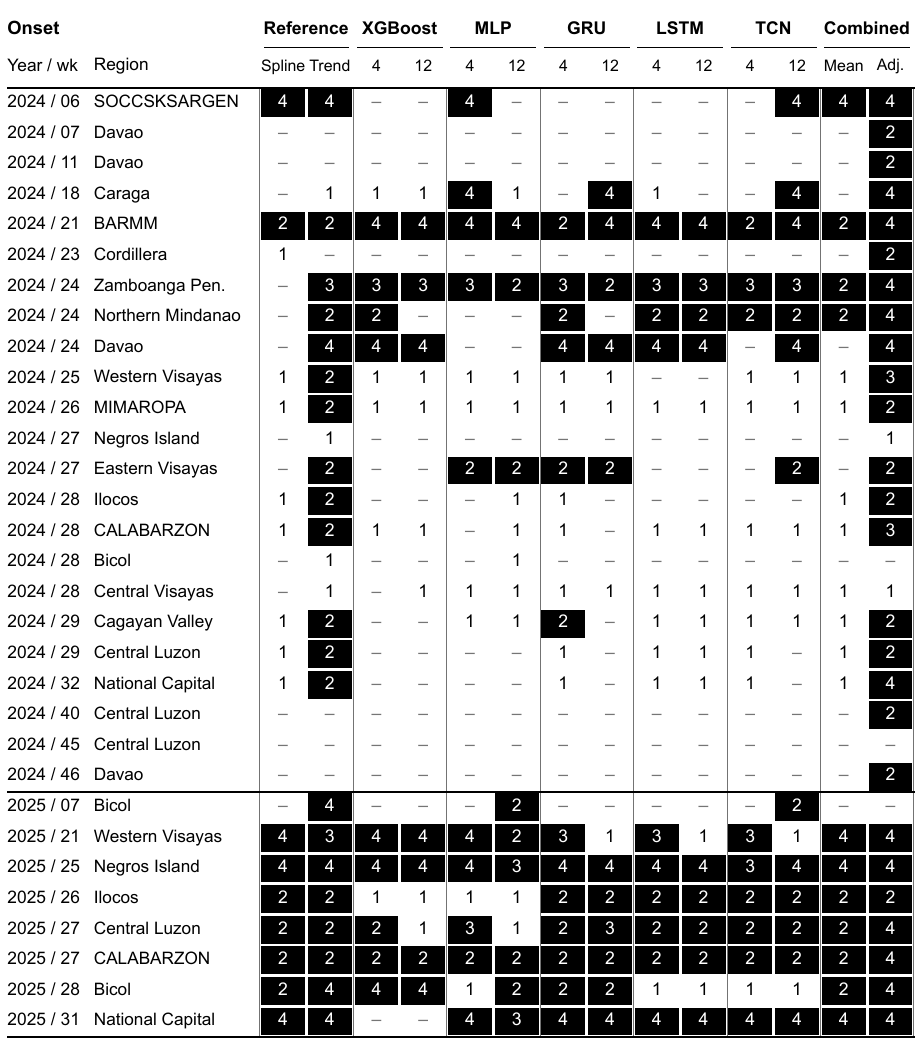}
\caption{Weeks of advance warning for the 31 episodes using forecasts made four weeks in advance.}
\label{fig:episodeleads}
\end{figure}

Numbers below model names denote the length of the case history. A dash indicates a missed episode. Black cells indicate warnings issued at least two weeks before onset. Mean and Adj.\ denote the equal average and the estimated correction using the GRU with four weeks of counts, respectively. The reference forecasts are those of the Bayesian spline and linear trend models.

\clearpage
\begingroup
\fontsize{10}{12}\selectfont
\let\preprintbib\thebibliography
\renewcommand{\thebibliography}[1]{\preprintbib{#1}\setlength{\itemsep}{4pt}\setlength{\parsep}{0pt}\interlinepenalty=10000}
\bibliographystyle{abbrvurl}
\bibliography{references}
\endgroup
\end{document}